\PassOptionsToPackage{table}{xcolor}
\documentclass[acmtog, nonacm]{acmart}
\usepackage{amsmath}
\usepackage{booktabs}
\usepackage{tikz}
\usepackage{dcolumn}
\usepackage{wasysym}
\setcopyright{none}
\acmDOI{}
\acmISBN{}
\AtBeginDocument{\setlength{\emergencystretch}{3em}}
\newcommand{\R}{\mathbb{R}}
\newcommand{\trace}{\text{tr}}
\makeatletter
\immediate\pdfobj stream attr{/N 3 /Alternate /DeviceRGB} file{srgb.icc}
\xdef\icc@obj{\the\pdflastobj}
\immediate\pdfobj{[/ICCBased \icc@obj\space 0 R]}
\xdef\icc@cs{\the\pdflastobj}
\pdfcatalog{/OutputIntents [<< /Type /OutputIntent /S /GTS_PDFA1 /OutputConditionIdentifier (sRGB IEC61966-2.1) /RegistryName (http://www.color.org) /Info (sRGB IEC61966-2.1) /DestOutputProfile \icc@obj\space 0 R >>]}
\AtBeginDocument{\pgfutil@addpdfresource@colorspaces{/DefaultRGB \icc@cs\space 0 R}}
\makeatother
\newcommand{\yes}{\CIRCLE}
\newcommand{\partly}{\LEFTcircle}
\newcommand{\no}{\Circle}
\definecolor{oursrow}{RGB}{232,240,250}
\definecolor{lfsss}{HTML}{5C636C}
\definecolor{lfrulec}{HTML}{BFC5CC}
\gdef\lfrowc{black}
\newcommand{\lfrs}{\color{\lfrowc}}
\newcommand{\lfgrey}{\gdef\lfrowc{lfsss}\color{lfsss}}
\newcolumntype{S}{>{\gdef\lfrowc{black}}l}
\newcolumntype{L}{>{\lfrs}l}
\newcolumntype{R}{>{\lfrs}r}
\newcolumntype{E}{>{\lfrs}D{.}{\lfrs.\aftergroup\lfrs}{2.4}}
\newcolumntype{F}{>{\lfrs}D{.}{\lfrs.\aftergroup\lfrs}{3.1}}
\newcolumntype{G}{>{\lfrs}D{.}{\lfrs.\aftergroup\lfrs}{2.1}}
\newcommand{\lfna}{\multicolumn{1}{c}{\lfrs--}}
\newcommand{\lfh}[1]{\multicolumn{1}{c}{#1}}
\newcommand{\lfmid}[1]{\smash{\raisebox{-0.5\normalbaselineskip}{#1}}}
\newcommand{\lfdesc}[1]{{\footnotesize\color{lfsss}#1}}
\newcommand{\lfrule}{\arrayrulecolor{lfrulec}\specialrule{0.3pt}{2pt}{2pt}\arrayrulecolor{black}}
\newlength{\tbTH}\newlength{\tbTW}\newlength{\tbsep}\newsavebox{\tbbox}
\newcommand{\tbsetup}{\setlength{\tbTH}{\dimexpr\ht\strutbox+\dp\strutbox+\baselineskip\relax}\setlength{\tbTW}{1.25\tbTH}}
\newcolumntype{J}{>{\gdef\lfrowc{black}}w{c}{\tbTW}}
\newcolumntype{H}{>{\lfrs}D{.}{\lfrs.\aftergroup\lfrs}{3.4}}
\newcolumntype{K}{J S L R R R H E E E E E F G R}
\newcommand{\tbthumbfile}[2]{\expandafter\def\csname tb@#1@thumb\endcsname{#2}}
\newcommand{\tbthumbbox}[1]{\makebox[\tbTW]{\vbox to\tbTH{\vss\hbox{\includegraphics[width=\tbTW,height=\tbTH,keepaspectratio]{\csname tb@#1@thumb\endcsname}}\vss}}}
\newcommand{\tbthumb}[1]{\smash{\raisebox{\dimexpr\ht\strutbox-\tbTH\relax}{\tbthumbbox{#1}}}}
\newcommand{\tbdef}[7]{\expandafter\def\csname tb@#1@name\endcsname{#2}\expandafter\def\csname tb@#1@facts\endcsname{#3}\expandafter\def\csname tb@#1@ours\endcsname{#4}\expandafter\def\csname tb@#1@lab\endcsname{#5}\expandafter\def\csname tb@#1@sss\endcsname{#6}\expandafter\def\csname tb@#1@exact\endcsname{#7}}
\newcommand{\tbblock}[1]{\tbthumb{#1} & \csname tb@#1@name\endcsname & Ours & \csname tb@#1@ours\endcsname & \lfmid{\csname tb@#1@exact\endcsname} \\
  & \lfdesc{\csname tb@#1@facts\endcsname} & \lfgrey\csname tb@#1@lab\endcsname & \csname tb@#1@sss\endcsname & \\}
\tbdef{Ves}{Vessels}{24 parameters, cotangent Laplacian}
  {24 & 40 & 38{,}504 & 1.22 & 1.19 & 1.27 & 1.66 & 1.80 & 2.81 & 118.1 & 10.8}
  {SSS}
  {24 & 57 & 26{,}584 & 10.1 & 13.3 & 15.1 & 20.2 & 18.7 & 14.7 & 84.3 & 10.3}
  {102}
\tbdef{Gum}{Gummies}{20 parameters, volumetric Laplacian}
  {20 & 100 & 187{,}097 & 3.30 & 2.50 & 2.72 & 6.09 & 3.65 & 5.01 & 19.9 & 4.6}
  {SSS}
  {20 & 100 & 68{,}085 & 19.8 & 21.8 & 30.6 & 43.5 & 28.9 & 21.4 & 10.0 & 6.6}
  {17}
\tbdef{Sho}{Shoes}{6 parameters, cotangent Laplacian}
  {24 & 45 & 38{,}000 & 0.135 & 0.114 & 0.138 & 0.153 & 0.171 & 0.457 & 73.9 & 7.1}
  {SSS}
  {24 & 47 & 23{,}853 & 4.21 & 5.52 & 5.89 & 8.96 & 7.38 & 9.02 & 53.4 & 7.5}
  {68}
\tbdef{Hel}{Bicycle helmets}{23 parameters, cotangent Laplacian}
  {48 & 145 & 134{,}548 & 2.50 & 2.76 & 2.24 & 2.00 & 2.06 & 1.10 & 153.4 & 10.9}
  {SSS}
  {48 & 145 & 28{,}291 & 12.8 & 25.6 & 31.7 & 25.3 & 24.3 & 17.1 & 210.2 & 22.7}
  {217}
\tbdef{Pos}{Human bodies}{10 parameters, cotangent Laplacian}
  {17 & 43 & 53{,}970 & 3.72 & 2.72 & 2.08 & \lfna & 2.76 & 0.214 & 26.4 & 8.4}
  {SSS}
  {17 & 43 & 30{,}806 & 51.5 & 51.0 & 61.4 & \lfna & 57.7 & 20.8 & 46.2 & 7.4}
  {62}
\tbdef{Pro}{Ship propellers}{6 parameters, cotangent Laplacian}
  {24 & 33 & 38{,}000 & 0.113 & 0.260 & 0.217 & 0.264 & 0.247 & 0.130 & 73.4 & 9.4}
  {SSS}
  {24 & 34 & 17{,}385 & 4.39 & 22.4 & 45.5 & 54.8 & 36.3 & 29.4 & 53.3 & 7.0}
  {69}
\tbdef{Key}{Metallophone keys}{30 parameters, linear elasticity}
  {18 & 131 & 30{,}000 & 6.82 & 7.13 & 8.84 & \lfna & 7.95 & 2.12 & 133.5 & 14.0}
  {SSS}
  {18 & 144 & 41{,}597 & 433 & 118 & 102 & \lfna & 219 & 23.7 & 35.4 & 7.0}
  {385}
\tbdef{Hea}{Heat sinks}{6 parameters, volumetric Laplacian}
  {80 & 63 & 40{,}000 & 3.74 & 5.37 & 7.26 & 8.21 & 9.79 & 6.58 & 151.4 & 11.8}
  {SSS}
  {80 & 81 & 8{,}751 & 133 & 301 & 384 & 497 & 596 & 61.0 & 293.6 & 31.8}
  {305}
\AddToHook{shipout/after}{\ifnum\value{page}=17\balance\fi}
\pdfpageattr\expandafter{\the\pdfpageattr /Group << /S /Transparency /I true /CS /DeviceRGB >>}
\begin{document}

\title{Spectral Frame Fields over Shape Spaces}

\author{Vishnu Nittoor}
\affiliation{\institution{University of Toronto}
  \department{Computer Science}
  \city{Toronto}
  \country{Canada}}
\author{Otman Benchekroun}
\affiliation{\institution{MIT}
  \department{Department of Computer Science}
  \city{Cambridge}
  \country{USA}}
\affiliation{\institution{University of Toronto}
  \city{Toronto}
  \country{Canada}}
\author{Yue Chang}
\affiliation{\institution{University of Toronto}
  \city{Toronto}
  \country{Canada}}
\author{Ty Trusty}
\affiliation{\institution{University of Toronto}
  \city{Toronto}
  \country{Canada}}
\author{Eitan Grinspun}
\affiliation{\institution{University of Toronto}
  \department{Computer Science}
  \city{Toronto}
  \country{Canada}}

\begin{abstract}
Low-frequency eigenfunctions of differential operators are a natural reduced basis on a single shape, yet they cannot be consistently defined across shape spaces with multiple parameters due to eigenvalue crossings. The subspace they span, however, remains smooth through those crossings. We introduce \emph{spectral frame fields}, smoothly varying orthonormal bases for this subspace. Trained on eigensolves at sampled shapes, a single neural network over shape parameters and spatial position evaluates the frame on any mesh of any shape without solving an eigenproblem. We also learn projected linear operators and right-hand sides in the coordinates of our frame field, enabling fast sound design and linear reduced simulation with no meshing or operator assembly at query time. With no more precomputation time than Shape Space Spectra, our fields are up to two orders of magnitude more accurate in both eigenvalues and reconstruction of eigenvectors.
\end{abstract}

\ccsdesc[500]{Computing methodologies~Shape analysis}
\ccsdesc[300]{Computing methodologies~Physical simulation}
\ccsdesc[300]{Mathematics of computing~Partial differential equations}

\keywords{eigenvalue problem, shape space, parameterized shapes, modal analysis, reduced-order modeling}

\begin{teaserfigure}
  \centering
  \captionsetup{skip=4pt}\includegraphics[width=\textwidth]{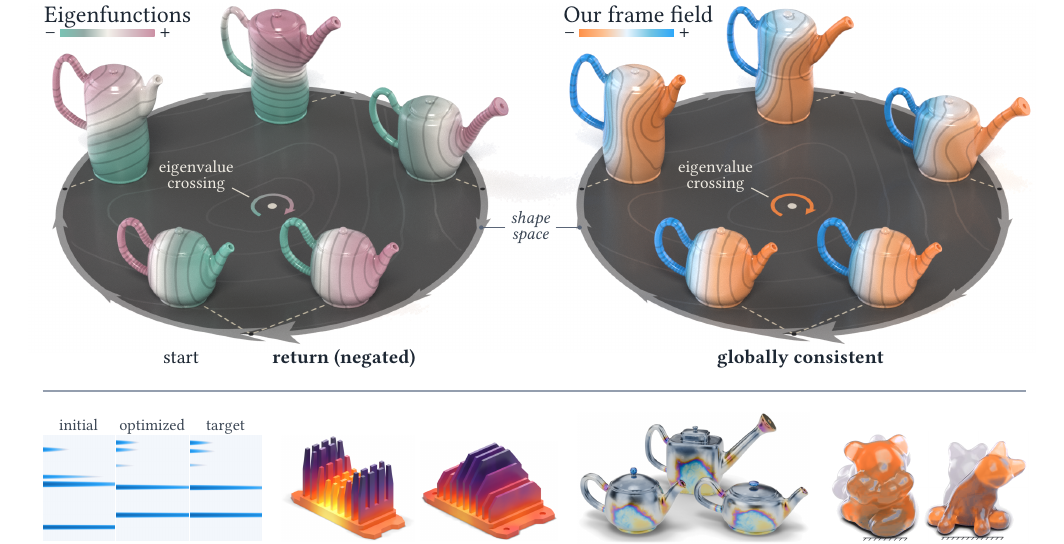}\caption{An eigenfunction transported smoothly around an eigenvalue crossing returns negated, whereas our spectral frame field provides a globally smooth basis for the low-frequency eigenspace. It enables fast linear sound design and heat conduction, supports texture transfer, and provides skinning weights for nonlinear elastodynamics over shape spaces.}
  \label{fig:teaser}\label{fig:applications}
  \Description{Top row shows two dark circular discs representing a shape space, each with five vessels arranged in a loop around a central point labeled eigenvalue crossing. On the left disc, labeled Eigenfunctions, green and rose contour bands rotate around the loop so the vessel returns negated. On the right disc, labeled Our frame field, orange and blue contour bands stay globally consistent around the loop. Below a horizontal divider line, four application examples appear from left to right, showing three blue frequency spectrograms labeled initial, optimized, and target, two finned solid heat sinks shaded from bright yellow at the heated base to dark purple at the fin tips, three metallic steel vessels sharing a heat-blued iridescent finish, and two translucent orange gummy animals, a bear and a cat, deformed over pale silhouettes of their rest shapes.}
\end{teaserfigure}

\maketitle

\section{Introduction}
\begin{figure*}[t]
  \centering
  \includegraphics[width=0.93\textwidth]{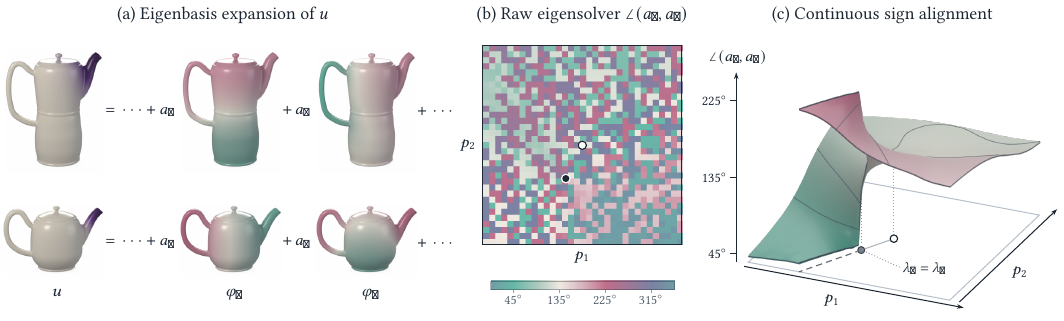}
  \caption{Eigenfunctions cannot be defined consistently around a crossing. Expanding a smooth spout bump $u$ on two kettles shows their modes trading patterns across the shape space. Even though the eigenfunctions are uniquely determined up to sign away from $\lambda_1 = \lambda_2$, a per-shape eigensolver assigns arbitrary signs and any continuous choice leaves a seam; transporting along rays from the reference (open circle) tears $\angle(a_1, a_2)$ by $180^\circ$.}
  \Description{Three-panel diagram showing why individual eigenfunctions cannot be signed consistently over a two-parameter shape space of kettles. On the left, two rows expand a smooth purple spout bump u on a tall kettle and a wide kettle whose sage-and-rose eigenfunctions phi_1 and phi_2 trade vertical and horizontal dipole patterns. In the middle, a raw per-shape eigensolver produces a random mosaic of coefficient angles angle(a_1, a_2) over the parameter square (p_1, p_2). On the right, transporting signs continuously along rays from the reference shape (open circle) yields a helical surface of angle(a_1, a_2) that still tears abruptly by 180 degrees behind the eigenvalue crossing lambda_1 equals lambda_2.}
  \label{fig:page2}
\end{figure*}

Strike a shape, heat it, or deform it, and most of its response unfolds in a small alphabet of smooth patterns. These patterns are the low-frequency eigenfunctions, or \emph{modes}, of differential operators on the shape, such as the Laplacian and the elastic energy Hessian. Written in this alphabet, a response takes a few dozen coefficients instead of thousands of per-vertex values, and a linear problem on the shape shrinks to a small system. Every shape thus comes with its own natural reduced coordinate system, the one behind modal sound and reduced simulation \citep{vandendoel1998, obrien2002, pentland1989}.

Shapes rarely exist in isolation. In engineering and design, a geometry is controlled by parameters such as the bevel angle or wall thickness of a CAD part, giving rise to a continuous family of related shapes, a \emph{shape space}. In tasks like parametric simulation and inverse design, we want to compare and optimize physical behavior across a shape space without expensive per-shape solves. To work in reduced coordinates, we need a basis of functions over shape space in which smoothly varying physical fields have smoothly varying coordinates.

Unfortunately, eigenfunctions do not form a smooth, globally consistent basis over shape spaces. At \emph{eigenvalue crossings}, where two eigenvalues coincide, their eigenfunctions have no distinct identities, since any orthogonal rotation within their eigenspace is also an eigenfunction \citep{golub2013matrix}. Passing through a crossing, the two modes trade places, so an eigensolver that sorts by eigenvalue abruptly swaps them (\emph{mode swapping}). The trouble is not confined to exact crossings. Along a path through shape space passing close to a crossing, two eigenvalues approach and separate while their eigenfunctions rapidly rotate into each other over a narrow region (\emph{mode veering}~\citep{perkins1986veering}). Because their shape-parameter derivatives explode near a crossing, a small design change can scramble the reduced coordinates of a physical field even when the shape and its response barely change.

To preserve mode identity across swapping and veering, \emph{mode-tracking} methods follow each eigenfunction step by step along a path \citep{kim2000mac, eldred1995mode}. Even flawless tracking cannot make individual modes consistent across two or more shape parameters. Consider a two-parameter shape space where two modes meet at a crossing, and trace a closed loop in parameter space around that crossing. Continuously tracking one mode along the loop keeps its identity unambiguous at every step, yet it returns to the starting shape with its sign flipped~\citep{berrywilkinson1984diabolical} (Figure~\ref{fig:teaser}, top left). Any global assignment of those modes must therefore introduce a discontinuity where reduced coordinates jump abruptly (Figure~\ref{fig:page2}). This problem belongs to the eigenfunctions themselves, not to path tracking. For instance, Shape Space Spectra~\citep{changyue2025shapespacespectra} trains a neural network over a shape space, yet because it targets individual eigenfunctions, that learning goal is ill-posed due to the global inconsistencies induced by crossings.

We construct a smooth, globally consistent reduced coordinate system based on a classical insight from \citet{Kato:1980:PerturbationTF}.\par\nopagebreak\vspace{4pt}\noindent\hspace*{0.6em}{\color{black!35}\vrule width 1.5pt}\hspace{0.7em}\parbox{\dimexpr\linewidth-1.6em\relax}{\strut Although individual eigenfunctions can break down at eigenvalue crossings, the \emph{subspace} spanned by them stays smooth.\strut}\par\vspace{4pt}\noindent This subspace admits a smooth orthonormal basis over a box of shape parameters \citep{husemoller1994fibre}. Downstream tasks such as sound design and reduced simulation need only a basis of this subspace, not individual eigenfunctions, so we learn one directly. We call an ordered orthonormal basis of a subspace of functions a \emph{frame}, and a smooth map from shape parameters to frames a \emph{frame field}. A \emph{spectral frame field} is a frame field whose basis functions at each shape span the lowest-frequency eigenfunctions of a given differential operator.

We represent a spectral frame field with a single neural network over shape parameters and spatial position. In practice, designs across a shape space rarely share the same discretization, as resolution, connectivity, and even genus can change from one design to the next. Because our network takes spatial positions rather than vertex indices, we can evaluate it on any mesh of any shape in the space with no eigensolve at query time. The resulting frame stays smooth and consistent through crossings (Figure~\ref{fig:teaser}, top right). With no more precomputation time than Shape Space Spectra, it lowers both eigenvalue error and the reconstruction error of the eigenvectors by up to two orders of magnitude.

In a reduced basis, the differential operator and right-hand side of a linear PDE project to a small matrix and vector, yet forming them typically still requires meshing each new shape and assembling the full system. With a spectral frame field, because the basis varies smoothly across the shape space, the entries of that small matrix and vector vary smoothly too, so we can learn both in advance as functions of the shape parameters. At query time, this enables fast parametric solves and inverse design with no meshing, operator assembly, or eigensolves, which we demonstrate by optimizing the modal pitches and strike amplitudes of a metallophone key and solving steady heat conduction in a heat sink. When a task requires spatial basis functions on the geometry itself, such as transferring textures or using them as skinning weights, we evaluate our frame field directly on the shape's mesh (Figure~\ref{fig:teaser}).

In summary, we make three contributions. First, we introduce spectral frame fields over shape spaces, a smooth orthonormal basis for the lowest-frequency invariant subspace across varying geometries and topologies. Second, we represent a spectral frame field with a single neural network that provides an explicit spatial basis on any mesh of any shape in the space with no eigensolve at query time, supporting full-field reconstruction, function transfer, and skinning weights for reduced elastic simulation. Third, we learn projected linear operators and right-hand sides in the frame for fast linear parametric simulation and inverse design, with no meshing or operator assembly at query time. We evaluate our fields across eight shape spaces with operators spanning the surface Laplacian, volumetric Laplacian, and elastic energy Hessian, and demonstrate them on modal sound design, landmark-free shape correspondence, steady heat conduction, and reduced elastodynamics.

\section{Related work}
\begin{table}[t]
\centering
\footnotesize
\setlength{\tabcolsep}{3.0pt}
\renewcommand{\arraystretch}{1.2}
\caption{Feature comparison of reduced-basis and spectral methods over parameter spaces (\yes\ yes, \partly\ partial, \no\ no, -- n/a). A ``smooth target'' varies smoothly through crossings while separated from higher modes. \citet{marzari1997wannier} define bases only on a grid; \citet{amsallem2016arbitrary} match only reduced operators, against a single reference.}
\label{tab:related}
\newcommand{\thdr}[1]{\multicolumn{1}{c}{\scriptsize\begin{tabular}[b]{@{}c@{}}#1\end{tabular}}}
\begin{tabular}{@{}l ccccc@{}}
\toprule
Method
  & \thdr{Smooth\\target}
  & \thdr{No fixed\\reference}
  & \thdr{Explicit\\basis at all\\parameters}
  & \thdr{Varying\\geometry}
  & \thdr{Varying\\mesh} \\
\midrule
\citet{changyue2025shapespacespectra} (SSS) & \no     & \yes & \yes    & \yes & \yes \\
\citet{li2026den}                           & \yes    & \yes & \yes    & \no  & \no  \\
\citet{guan2019quasidiabatic}               & \yes    & \yes & \no     & \yes & --  \\
\citet{marzari1997wannier}                  & \yes    & \yes & \partly & \no  & \no  \\
\citet{grubisic2023collocation}             & \yes    & \no  & \yes    & \no  & \no  \\
\citet{amsallem2016arbitrary}               & \partly & \no  & \no     & \yes & \yes \\
\midrule
\rowcolor{oursrow}
\textbf{Ours}                               & \yes    & \yes & \yes    & \yes & \yes \\
\bottomrule
\end{tabular}
\end{table}

Low-frequency Laplacian and elastic eigenfunctions are standard coordinates for modal deformation, dynamics, and animation \citep{pentland1989, kry2009, hildebrandt2011, benchekroun2023}, modal sound \citep{vandendoel1998, obrien2002}, and spectral filtering \citep{levy2006laplace, vallet2008spectral}; they also underpin basis-invariant descriptors \citep{sun2009hks} and learning on surfaces \citep{sharp2022diffusionnet}. When eigenbases are computed independently per shape and used directly as reduced coordinates, however, they differ across shapes in sign, ordering, and orthogonal mixing among repeated or closely spaced modes. Reduced coefficients therefore cannot be compared or transferred between shapes directly.

\paragraph{Aligning eigenbases across finite sets of shapes.} To address this mismatch, prior methods relate or align precomputed eigenbases across discrete pairs and finite collections of shapes. For a pair of shapes, \citet{ovsjanikov2012functional} recover point-to-point correspondences by relating their fixed eigenbases through a linear \emph{functional map} estimated from matching descriptors or landmarks. Extending this idea to a finite collection, \citet{huang2014functional} synchronize noisy pairwise functional maps to recover globally consistent maps and a shared latent basis. Rather than keeping each shape's eigenbasis fixed and mapping between them, \citet{kovnatsky2013coupled} rotate the truncated Laplacian eigenbases of a pair or finite collection of shapes so that corresponding basis functions agree on matching landmarks or regions, calling the result \emph{coupled quasi-harmonic bases}. These bases combine the lowest eigenfunctions orthogonally while still regularizing toward them, and are constructed only for a fixed set of shapes with known correspondences. For learning tasks that take precomputed eigenvectors as input features, architectures such as SignNet and BasisNet instead build sign and basis invariance directly into the network \citep{lim2023signnet}, without producing an aligned basis. All of these methods act after the fact on eigenbases computed separately for each shape. They can align a given set of shapes, or make a network insensitive to the choice of basis, but none defines a basis that varies continuously as the shape changes, which is what we construct.

\begin{figure*}[t]
  \centering
  \includegraphics[width=\textwidth]{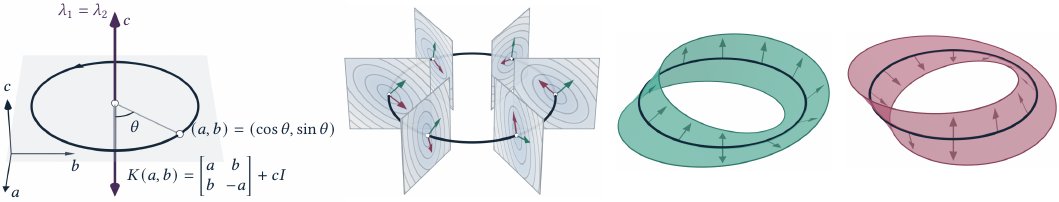}
  \caption{Eigenvectors are globally inconsistent. Looping around the equal-eigenvalue line of $2 \times 2$ symmetric matrices turns both by $180^\circ$, so each sweeps a M\"obius band and returns negated.}
  \Description{Four-part diagram of the 2x2 symmetric matrix family K(a,b) + cI. On the left, a circular loop in the (a,b) plane encircles the vertical c axis where the two eigenvalues coincide. In the middle, orthogonal green and rose eigenvector pairs plotted on quadratic contour planes rotate gradually around the loop. On the right, the green and rose eigenvectors each sweep a M\"obius band over the loop and return with reversed sign.}
  \label{fig:mobius}
\end{figure*}

\paragraph{Tracking modes and subspaces along a path.} In structural optimization, mode-tracking methods follow individual eigenfunctions from step to step along a one-parameter path of designs, by correlation \citep{kim2000mac} or perturbation \citep{eldred1995mode}. A central difficulty is mode veering \citep{perkins1986veering}, or avoided crossings \citep{vonneumann1929}, where two modes rapidly exchange their patterns on a path that passes near a crossing. Rather than tracking individual modes through veering and crossings, Kato's parallel transport \citep[Ch.~II, \S4.2]{Kato:1980:PerturbationTF} and numerical invariant-subspace continuation \citep{bindel2006continuation} track the \emph{subspace} spanned by those modes, transporting a smooth basis along a one-parameter interval without requiring its vectors to remain eigenfunctions. This construction remains well defined as long as that subspace stays separated from the rest of the spectrum. In two or more parameters, however, two distinct obstructions arise. For individual eigenfunctions, a closed loop enclosing a crossing reverses the sign of a tracked eigenfunction, as \citet{berrywilkinson1984diabolical} observed in a family of triangles (Figure~\ref{fig:mobius}; Section~\ref{sec:eigenpairs}), ruling out a globally continuous eigenbasis. Even for a separated subspace, zero-twist parallel transport of a subspace frame depends on the path taken between shapes, so parallel transport cannot define a single-valued frame over the whole space (Section~\ref{sec:subspaces-frames}). With two or more shape parameters, neither tracking modes nor zero-twist parallel transport along paths gives, in general, a single-valued smooth basis over the whole space.

\paragraph{Learned eigenfunctions and eigenspaces.} To obtain reduced coordinates across an entire shape space, Shape Space Spectra (SSS) \citep{changyue2025shapespacespectra} learns eigenfunctions as spatial neural fields over continuously parameterized shape families from an inside/outside indicator function alone, minimizing a variational objective over nested subspaces without training meshes or eigensolves. To keep modes from swapping at eigenvalue crossings, it reorders them by eigenvalue at each step and reflects this reordering in backpropagation through causal gradient filtering. Yet in two or more parameters, an eigenvalue crossing induces a global obstruction throughout the shape space, not merely a local swap in order (Section~\ref{sec:eigenpairs}). Because its target remains each individual eigenfunction, no continuous map over the space can in general match that target.

To avoid the sign and basis ambiguity of regressing individual eigenvectors, other neural methods predict a subspace as a whole with basis-invariant losses, a general task \citet{fanaskov2025subspace} formulate as \emph{subspace regression}. Closer to our motivation, \citet{li2026den} apply subspace regression to a parametric non-self-adjoint eigenvalue problem as a PDE coefficient field varies, targeting the eigenspace directly to stay stable across eigenvalue crossings and mode swapping, with local stability guarantees. Unlike our setting, where the geometry and mesh change across the shape space, their network operates on one fixed domain and mesh, and it still assembles the full discrete operators at each query to extract eigenpairs. Also on a single fixed domain, \citet{kamkari2026onb} learn an orthonormal basis of a function space, including operator eigenfunctions, by transforming a reference basis via a learned ODE on the orthogonal group, without conditioning on varying shapes.

Other methods accelerate eigenanalysis on arbitrary unseen shapes directly from discrete geometry, without shape parameters. NeuralSound \citep{jin2022neuralsound} maps $k$ random vectors on a voxel grid into a $2k$-dimensional search space refined by Rayleigh--Ritz and LOBPCG for fast elastic modal analysis, so its span depends on the random draw rather than the shape alone. NEO \citep{yang2026neo} maps weighted points to functions spanning the low-frequency Laplace--Beltrami eigenspace and extracts eigenpairs within that span; as its authors observe, this eigenspace stays well defined where individual eigenfunctions are ambiguous, and we use a loss of the same form as NEO's span loss (Section~\ref{sec:learn}). NEO predicts this span one input shape at a time rather than over a parameterized shape space, and neither method takes shape parameters; both discretize each query shape and assemble its sparse operator for every modal or physical solve.

\paragraph{Smooth subspace bases over multiple parameters.} To stay smooth as multiple parameters vary, several constructions work in smooth bases of an invariant subspace rather than individual eigenfunctions. In quantum chemistry, \emph{diabatic} and \emph{quasi-diabatic} bases replace individual eigenstates with smooth bases of their span across molecular geometries \citep{mead1982diabatic, baer2002introduction}, and \citet{guan2019quasidiabatic} train neural networks to predict reduced operators in such a basis without representing the basis functions themselves. In solid-state physics, \citet{marzari1997wannier} construct localized \emph{Wannier functions} for a fixed crystal on a discrete parameter grid by minimizing their global spread, splitting it into a part fixed by the subspace and a part controlled by the choice of basis, an analog of our twist term in Section~\ref{sec:subspaces-frames}. In numerical PDEs, \citet{grubisic2023collocation} project a reference basis onto each eigenspace and fit a multi-parameter polynomial to the projected basis through crossings. Their construction works on a single domain and mesh with a varying diffusion coefficient, and requires the projected reference basis to remain linearly independent at every parameter. None of these approaches yields basis functions that can be evaluated on a new geometry or on a new mesh of it.

\paragraph{Parametric reduced-order models.} To accelerate linear solves across a parameter space, reduced-order models replace each full solve with a small one projected onto a reduced basis \citep{benner2015pmorsurvey}, classically built from offline solves at sampled parameters \citep{fox1971approximate, almroth1978automatic, noor1980reduced, sirovich1987snapshots, rozza2008reducedbasis, quarteroni2016rbbook}. Similarly, eigenvector continuation projects onto a basis of sampled eigenvectors \citep{frame2018eigenvector}, as \citet{bruyns2007tracking} did earlier for a shape-changing instrument. For affinely parameterized PDEs, including geometries mapped back to a single reference domain, reduced-basis methods split offline and online work to solve linear problems without query-time assembly and with error bounds \citep{rozza2008reducedbasis, quarteroni2016rbbook}. Because these methods combine snapshots as vectors on one shared or reference mesh, however, they do not apply when mesh connectivity or topology varies across shapes. A line of work interpolates sampled reduced models instead, interpolating subspaces \citep{amsallem2008interpolation} or reduced operators \citep{amsallem2011online} on a shared mesh, and, across meshes, matching only the reduced operators to a single reference \citep{amsallem2016arbitrary}. Across meshes, this gives online solves without assembly, but no basis is aligned across meshes or defined at an unsampled shape; our frame field provides both.

\paragraph{Summary.} Table~\ref{tab:related} compares representative multi-parameter methods across the properties of a continuous shape-space basis. Following the subspace viewpoint of \citet{li2026den}, NEO, and the smooth-basis constructions above, we learn a single explicit frame field over shape parameters and spatial position for the lowest-frequency invariant subspace. Wherever those lowest modes remain separated from higher modes, this subspace provides a smooth learning target with no fixed reference and no shared mesh. In that frame we also learn the projected linear operators and right-hand sides needed to solve linear problems in reduced coordinates without meshing or operator assembly at query time (Section~\ref{sec:learnop}).

\section{Background}
\label{sec:background}

\subsection{Meshes and operators over shape space}

We consider a family of shapes that varies smoothly with a shape parameter $p \in [0, 1]^d$. Each shape is discretized by a mesh with vertex positions $V(p)$ and elements $T(p)$, triangles or tetrahedra, whose vertex count and connectivity may change with $p$. On this mesh we have a symmetric positive semidefinite operator $K(p)$ and a symmetric positive definite mass matrix $M(p)$, both square matrices of dimension $n(p)$. We are interested in the generalized eigenproblem
\begin{equation}
  K(p)\, \varphi = \lambda\, M(p)\, \varphi.
\end{equation}

\begin{figure*}[t]
  \centering
  \includegraphics[width=\textwidth]{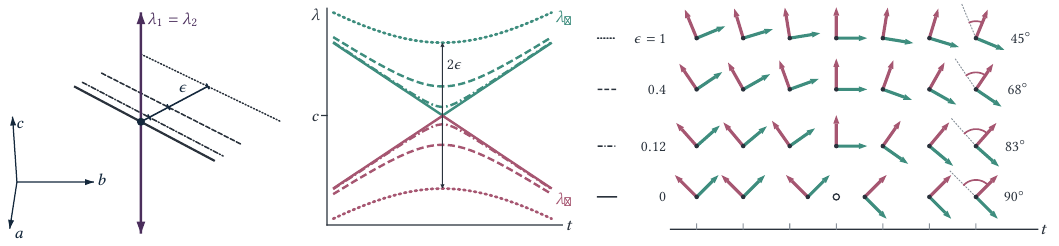}
  \caption{Mode veering along four paths passing the equal-eigenvalue line of $2 \times 2$ symmetric matrices at distance $\epsilon$. Smaller $\epsilon$ turns the eigenvectors faster toward each other, ending in an abrupt $90^\circ$ rotation at the crossing ($\epsilon = 0$).}
  \Description{Three panels: four parallel straight paths beside the line of equal eigenvalues; the two eigenvalues along each path; and rows of eigenvector pairs at stations along each path.}
  \label{fig:veerpath}
\end{figure*}

\subsection{Invariant subspaces and Ritz values for a fixed operator}

\label{sec:fixed}

Fix $p$ and write $K = K(p)$ and $M = M(p)$, so that the eigenproblem reads
\begin{equation}
  K\varphi = \lambda M\varphi .
  \label{eq:pencil}
\end{equation}

Because $K$ is symmetric positive semidefinite, it may have an $r$-dimensional kernel ($\lambda = 0$, e.g., $r = 1$ for the constant mode of a Laplacian or $r = 6$ for the rigid motions of linear elasticity); let $R \in \R^{n \times r}$ be an $M$-orthonormal basis of this kernel ($R^\top M R = I$). Let the remaining $n - r$ eigenvectors of \eqref{eq:pencil} be $\varphi_1, \dots, \varphi_{n-r}$, taken $M$-orthonormal ($\varphi_i^\top M \varphi_j = \delta_{ij}$) and $M$-orthogonal to the kernel ($R^\top M \varphi_j = 0$), with strictly positive eigenvalues \[0 < \lambda_1 \leq \dots \leq \lambda_{n-r}.\]

A subspace is \emph{invariant} if $M^{-1}K$ maps it into itself; equivalently, it is the span of some of the eigenvectors. Excluding the kernel, the \emph{lowest-frequency invariant subspace} of dimension $k$ is $\operatorname{span}\{\varphi_1, \dots, \varphi_k\}$. If $\lambda_k = \lambda_{k+1}$, any mixture of $\varphi_k$ and $\varphi_{k+1}$ may fill the last slot and ``the lowest-frequency invariant subspace'' is no longer uniquely defined.

When $\lambda_k < \lambda_{k+1}$, the lowest-frequency invariant subspace is the span of any minimizer of the Rayleigh trace
\begin{equation}
  \mathcal{T}(W) = \trace(W^\top K W)
  \label{eq:trace}
\end{equation}
over \emph{$M$-orthonormal frames} $W \in \R^{n \times k}$ that are $M$-orthogonal to the kernel ($W^\top M W = I$ and $R^\top M W = 0$).

For any such frame $W$, the eigenvalues $\theta_1, \dots, \theta_k$ of $W^\top K W$ are called the \emph{Ritz values} of $\operatorname{span} W$, and their sum $\sum_{i=1}^k \theta_i$ equals $\mathcal{T}(W)$. Each $\theta_i$ is a function of the span of $W$ alone, and they bound the positive eigenvalues from above (Courant--Fischer min-max theorem):
\begin{equation}
  \theta_j \ge \lambda_j, \qquad j = 1, \dots, k.
  \label{eq:interlacing}
\end{equation}
When $W$ minimizes $\mathcal{T}$, its Ritz values are exactly $\lambda_1, \dots, \lambda_k$.

So for one shape the subspace is defined, and found by minimizing $\mathcal{T}$. In Section~\ref{sec:over}, we study how it varies with $p$.

\section{Eigenfunctions and their subspaces over shape space}
\label{sec:over}

\subsection{Eigenfunctions and degeneracy}
\label{sec:eigenpairs}

\begin{figure}[b]
  \centering
  \includegraphics[width=\columnwidth]{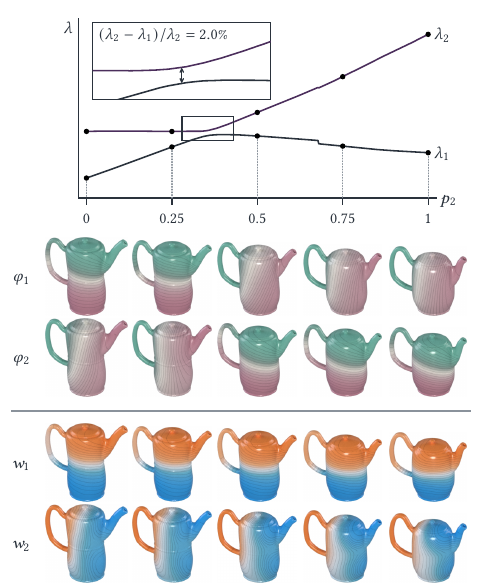}
  \caption{On a kettle path where $\lambda_1$ and $\lambda_2$ approach without crossing, eigenfunctions $\varphi_1$ and $\varphi_2$ trade patterns, whereas our frame functions $w_1$ and $w_2$ (matched at $p_2 = 0$ by one constant rotation) stay smooth.}
  \Description{Top plot shows eigenvalues lambda_1 and lambda_2 approaching to within 2.0 percent without crossing along a parameter path p_2 from 0 to 1. Middle two rows of five kettles show eigenfunctions phi_1 and phi_2 trading their green and rose spatial patterns across the near-crossing. Bottom two rows show our frame functions w_1 and w_2 staying smooth in orange and blue along the same path.}
  \label{fig:modes-trade}
\end{figure}

\begin{figure}[t]
  \centering
  \includegraphics[width=\columnwidth]{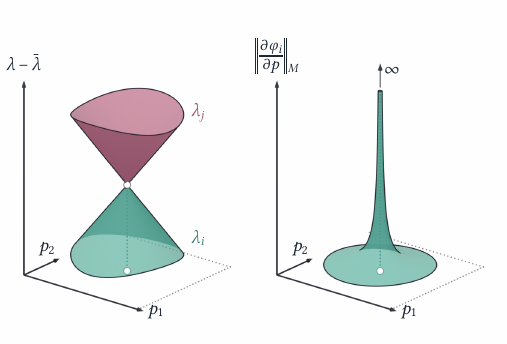}
  \caption{Eigenvector derivatives blow up at crossings. Where two eigenvalues meet in a double cone, their slopes stay finite, whereas $\|\partial \varphi_i / \partial p\|_M$ diverges inversely with the eigenvalue gap (Eq.~\eqref{eq:oneformula}).}
  \Description{Two 3D plots over a two-parameter plane (p_1, p_2). The first shows two eigenvalue sheets lambda_i and lambda_j meeting at a point as a double cone centered on their mean. The second shows the M-norm of the eigenvector derivative growing as a tall spike toward infinity directly above the crossing point.}
  \label{fig:blowup}
\end{figure}

Eigenvectors $\varphi_i$ and $\varphi_j$ are badly behaved near a crossing, a point where $\lambda_i=\lambda_j$: they return negated when transported around the crossing (Figures~\ref{fig:teaser} and~\ref{fig:mobius}), exchange their patterns on a path that passes near it (Figures~\ref{fig:veerpath} and~\ref{fig:modes-trade}), and have derivatives that grow without bound as the path approaches it (Figure~\ref{fig:blowup}). It is known that these points form a subset of codimension two in the space of symmetric operators \citep{vonneumann1929}, and so also a $(d-2)$-dimensional subset of the parameter space of a generic family of symmetric matrices with $d$ parameters.

\paragraph{A $2\times2$ example.} Any symmetric $2\times2$ matrix can be written as \[\begin{pmatrix}a&b\\b&-a\end{pmatrix}+cI\] for $a,b,c\in\R$. Writing $(a,b)=\rho(\cos\theta,\sin\theta)$, its eigenvectors are
\[
 \begin{pmatrix}-\sin(\theta/2)\\\cos(\theta/2)\end{pmatrix},
 \qquad
 \begin{pmatrix}\cos(\theta/2)\\\sin(\theta/2)\end{pmatrix},
\]
with eigenvalues $\lambda_1 = c-\rho$ and $\lambda_2 = c+\rho$, which are equal exactly on the line $\R I$, where $\rho=0$. Note that the eigenvectors change in $\theta$ at \emph{half} the rate compared with the matrix! A loop going once around $\R I$ changes $\theta$ by $2\pi$, so both eigenvectors return negated (Figure~\ref{fig:mobius}).

It is a topological property of how the curve of matrices is linked with the line $\R I$ where its eigenvalues are equal, and exists regardless of how close each point on the curve is to the line. Since each eigenspace is strictly 1-dimensional wherever the eigenvalues are different, these obstructions come from the eigenvectors themselves and cannot be removed by a choice of eigensolver.

Over the $(a,b)$ plane the two eigenvalues form a double cone with its tip at $\rho=0$ (Figure~\ref{fig:blowup}, left), a \emph{conical degeneracy} \citep{berrywilkinson1984diabolical}. The eigenvalue gap $2\rho$ grows linearly with the distance to the tip, and a generic crossing in a family of symmetric matrices looks like this one to first order.

Now take a straight path that passes the line $\R I$ at a small distance without touching it: $(a,b)=\big((t-\epsilon)/\sqrt{2},\,(t+\epsilon)/\sqrt{2}\big)$ with $\epsilon\neq0$ fixed, as $t$ runs from large negative to large positive values. Along this path $\theta$ changes by nearly $\pi$, so the eigenvectors make nearly a quarter turn, each approaching the other's initial direction. The closer the path passes to the line, the faster they turn (Figure~\ref{fig:veerpath}). This is the phenomenon of ``mode veering'' in the engineering literature.
Figure~\ref{fig:modes-trade} shows this on a path through a two-parameter shape space of kettles, the same space used in Figure~\ref{fig:page2}. In a veering, mode tracking \citep{kim2000mac,eldred1995mode} faces a conflict between staying on one eigenvalue curve and preserving a mode's pattern, and over two parameters a loop enclosing a crossing still negates the tracked mode (Figure~\ref{fig:mobius}).

In general, where $K$ and $M$ vary smoothly, differentiating $K\varphi_j=\lambda_j M\varphi_j$ and $\varphi_j^\top M\varphi_j=1$ at a simple eigenvalue gives the Hellmann--Feynman formula,
\begin{equation}
  \mathrm{d}\lambda_j = \varphi_j^\top \big(\mathrm{d}K - \lambda_j\, \mathrm{d}M\big) \varphi_j ,
  \label{eq:hellmann}
\end{equation}
while each eigenvector tilts toward the others at a rate divided by the corresponding eigenvalue gap:
\begin{align}
  \varphi_i^\top M\, \mathrm{d}\varphi_j
  &= \frac{\varphi_i^\top \big(\mathrm{d}K - \lambda_j\, \mathrm{d}M\big)\, \varphi_j}{\lambda_j - \lambda_i} \qquad (i \neq j),
  \label{eq:oneformula}\\
  \varphi_j^\top M\, \mathrm{d}\varphi_j
  &= -\tfrac{1}{2}\, \varphi_j^\top\, \mathrm{d}M\, \varphi_j .
  \nonumber
\end{align}

Equation~\eqref{eq:hellmann} involves no eigenvalue gap, so the eigenvalues change at a bounded rate even through a crossing $\lambda_i=\lambda_j$, where they stay continuous but need not be differentiable. Equation~\eqref{eq:oneformula}, by contrast, divides by the eigenvalue gap, so eigenvectors can turn rapidly as it closes. Figure~\ref{fig:blowup} illustrates this growth near a crossing.

\paragraph{Transport.} Take a path in parameter space along which $\lambda_{j-1}<\lambda_j<\lambda_{j+1}$. Once the sign of $\varphi_j$ is chosen at the start of the path, there is exactly one continuous choice of $\varphi_j$ along it. We call this the \emph{transport} of $\varphi_j$ along the path. Deforming the path without moving it across a crossing does not change the result. Transport around a loop that encloses a crossing, however, returns $-\varphi_j$ (Figures~\ref{fig:teaser} and~\ref{fig:mobius}), so transport along straight lines from a reference shape is discontinuous across the ray behind each crossing (Figure~\ref{fig:page2}). A frame field is defined without reference to a path: its value at a shape $p$ is $W(p)$, so each of its columns $w_j(p)$ is a single-valued function over shape space.

\subsection{Subspaces and frames}
\label{sec:subspaces-frames}

\begin{figure}[b]
  \centering
  \includegraphics[width=\columnwidth]{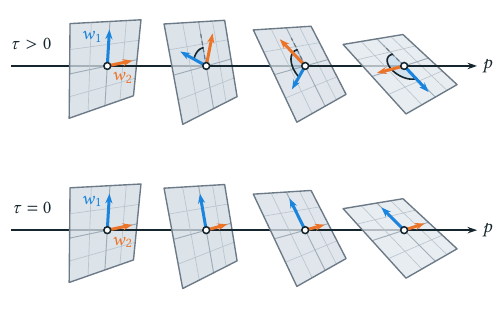}
  \caption{Many frames span the same subspace. Both frames $(w_1, w_2)$ follow the same tilting planes along $p$, spinning inside them when our twist $\tau > 0$ and moving only as much as needed to span the subspace when $\tau = 0$.}
  \Description{Two rows of four 3D tilted square planes evolving from upright to reclined along a shape-parameter axis p, each holding a blue w_1 and orange w_2 orthonormal frame. In the top row (tau > 0), the arrows spin across the plane grid with dark angle arcs relative to the dashed zero-twist reference; in the bottom row (tau = 0), both arrows tilt in 3D with the planes while remaining locked to the plane grid.}
  \label{fig:decomp}
\end{figure}

\begin{figure*}[t]
  \centering
  \includegraphics[width=\textwidth]{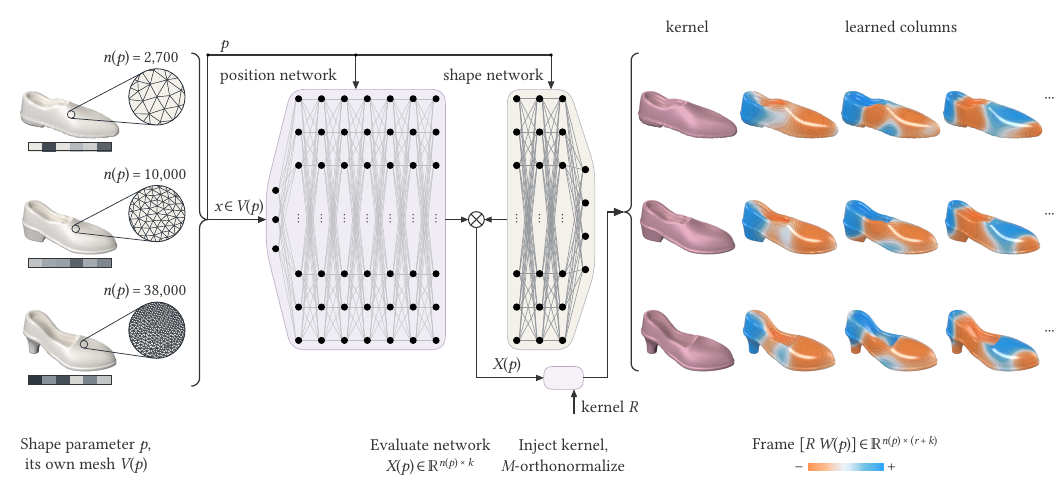}
  \caption{Evaluating a spectral frame field. A FiLM-modulated DeepONet maps shape parameters $p$ and mesh vertices $V(p)$ to a consistent $M$-orthonormal frame $[R\;W(p)]$, shown for three of $24$ learned columns on three shoes.}
  \Description{Architecture diagram showing three differently meshed shoes (2,700, 10,000, and 38,000 vertices) with parameter vectors p entering a FiLM-modulated position network and a shape network whose outputs combine into X(p), followed by injecting the kernel R and M-orthonormalizing to yield consistent orange-and-blue learned columns W(p) across all three shoes.}
  \label{fig:pipeline}
\end{figure*}

If individual eigenvectors cannot be followed across shape space, what can? We group the lowest $k$ positive modes, $\Phi=[\varphi_1\cdots\varphi_k]$, into a band and follow their span, the lowest-frequency invariant subspace $\mathcal{U}(p)=\operatorname{span}\Phi(p)$. Throughout this subsection, assume that the band-edge eigenvalue gap $\lambda_{k+1}-\lambda_k$ stays open, discussed in Section~\ref{sec:band-edge}.

The $M$-orthogonal projector $P=\Phi\Phi^\top M$ describes this subspace without choosing signs or an ordering of its modes. When $r = 0$, expanding its derivative with \eqref{eq:oneformula} and collecting terms with modes outside the band, $\Phi_\perp=[\varphi_{k+1}\cdots\varphi_n]$, gives
\begin{align}
  \mathrm{d}P &= \big(\Phi_\perp C\, \Phi^\top + \Phi\, C^\top \Phi_\perp^\top\big) M
  + P M^{-1}\, \mathrm{d}M\, (I - P), \label{eq:dP}\\
  C_{ij} &= \frac{\varphi_i^\top \big(\mathrm{d}K - \lambda_j\, \mathrm{d}M\big)\, \varphi_j}{\lambda_j - \lambda_i}
  \qquad (i > k,\; j \le k). \nonumber
\end{align}
Every denominator in $C$ has magnitude at least the band-edge eigenvalue gap $\lambda_{k+1}-\lambda_k$. When $r > 0$, $\Phi_\perp = [\varphi_{k+1}\cdots\varphi_{n-r}]$ and the known smooth kernel $R$ contributes an additional off-band term whose coupling $R^\top M\,\mathrm{d}\Phi = -(\mathrm{d}R)^\top M \Phi - R^\top (\mathrm{d}M)\Phi$ involves no eigenvalue gap. No eigenvalue gap within the band appears, so the subspace stays smooth through internal crossings. Changing the signs or order of its modes leaves $P$ unchanged.

Since the parameter domain $[0, 1]^d$ has no holes and the subspace varies smoothly at every shape, a basis of it can be chosen smoothly over the whole box as described in a construction by \citet{husemoller1994fibre}. Moreover, it can be made $M$-orthonormal, as $M$-orthonormalizing it keeps it smooth. While we have a subspace, we do not yet have a set of coordinates for its functions. At each shape, its corresponding eigenvectors would provide such a coordinate system, but they cannot be chosen continuously. What is needed is a \emph{basis} $W(p)$ for the subspace that varies smoothly with $p$. We call this a frame field.

A smooth frame field is far from unique, since right-multiplying $W(p)$ by any smooth orthogonal $Q(p) \in O(k)$ spans the same subspace. Write $w_1,\dots,w_k$ for the columns of an $M$-orthonormal frame $W(p)$. Along a unit parameter direction $v$, the antisymmetric inner product
\[
 (S_v)_{ij}=\tfrac12\big(w_i^\top M\,\partial_v w_j-w_j^\top M\,\partial_v w_i\big)
\]
measures the rotation of the frame within the subspace while removing the stretching from a varying mass matrix $M$. Replacing $W$ by $WQ$ transforms this rotation to $S_v'=Q^\top S_v Q+Q^\top\partial_v Q$, whereas the remaining motion of $\partial_v W$ is fixed by the subspace itself. With one parameter $t$, solving $\partial_t Q=-S_t Q$ eliminates $S_t$ everywhere, leaving a frame that moves only to follow the subspace (Figure~\ref{fig:decomp}). For $d \ge 2$, zero-twist parallel transport is generally path-dependent and a twist-free frame does not exist in general \citep{mead1982diabatic}. We therefore measure the \emph{twist} at $p$ by averaging $\|S_v\|_F^2$ over unit box directions,
\[
 \tau(p)=\frac{1}{|\mathbb{S}^{d-1}|}\int_{\mathbb{S}^{d-1}}\|S_v\|_F^2\,\mathrm{d}v=\frac1d\sum_{a=1}^{d}\|S_{e_a}\|_F^2
\]
for any orthonormal $e_1,\dots,e_d$, and seek a frame with low twist. Turning within the span as the shape changes adds variation to the entries of quantities written in the frame's coordinates, such as reduced operators and function coefficients, without changing the subspace itself (Section~\ref{sec:learnop}).

\subsection{Band-edge eigenvalue gaps and changing discretizations}
\label{sec:band-edge}

Two things separate the account of Section~\ref{sec:subspaces-frames} from our setting. First, a field that is smooth everywhere can only approximate the lowest-frequency invariant subspace, because that subspace is itself discontinuous. Where the band-edge eigenvalue gap closes at a generic crossing, the $k$th and $(k+1)$st eigenvectors swap membership, and the subspace jumps even though the operator is continuous there. Second, the discretization need not be fixed, since the operator's degrees of freedom live on a mesh that may change in both resolution and topology across the parameter space. We will represent the basis vectors as continuous functions in space evaluated at any mesh on the geometry.

\section{Frame fields}

\subsection{Representing frame fields}
\label{sec:rep}

\begin{figure*}[t]
  \centering
  \includegraphics[width=\textwidth]{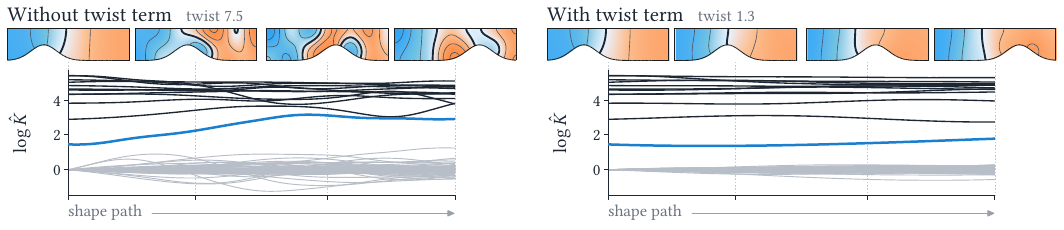}
  \caption{The twist regularizer smooths both the frame and its reduced operator. Along a sliding-arch path (a planar slab whose arch slides along it, a test family used only here; Laplacian, $k = 12$), a basis function and the entries of the log reduced operator $\log\hat{K}$ vary gently instead of oscillating.}
  \Description{Side-by-side comparison along four evenly spaced planar arch-slab shapes trained without (left) and with (right) the twist regularizer: top rows show frame function w1 with a thick nodal curve that tilts and splits without the regularizer and stays nearly vertical with it; bottom line plots show all entries of log K-hat changing rapidly on the left and smoothly on the right.}
  \label{fig:twist-frames}
\end{figure*}

Given that we have decided to learn a frame field, how should we represent it? A frame field is a map from the shape parameter $p$ to a basis of functions on the shape geometry at that parameter, varying smoothly with $p$. We represent it with a neural network that takes the shape parameter and a position and returns the values of the basis functions at that position, so it can be evaluated at the nodes of any mesh.
Given a mesh of the geometry with vertex positions $V(p)$ and mass matrix $M(p)$, the field produces a basis $[R(p)\;W(p)] \in \R^{n(p) \times (r + k)}$, with the $r$ columns of $R(p)$ spanning the operator's kernel and the $k$ learned columns $W(p)$, satisfying $[R\;W]^\top M [R\;W] = I$, in three steps (Figure~\ref{fig:pipeline}).

\begin{enumerate}
    \item \emph{Evaluate the network on the mesh.} The network takes the shape parameter and an evaluation position and returns $k$ values per degree of freedom at that position. Evaluated at the mesh's nodes and stacked, this gives a raw frame $X(p) \in \R^{n(p) \times k}$.
    \item \emph{Inject the kernel.} The $r$-dimensional kernel of Section~\ref{sec:fixed} is typically known analytically (the $6$ rigid motions for elasticity, the constants for the Laplacian) and can be encoded into the parameterization rather than learned. With its $M$-orthonormal basis $R \in \R^{n(p) \times r}$, the raw columns are projected $M$-orthog\-o\-nal to it and the kernel vectors are prepended: \[ X \gets \big[\, R \;\big|\; (I - R R^\top M)\, X \,\big]. \]\item \emph{$M$-orthonormalize.} $[R\;W] = X (X^\top M X)^{-1/2}$, the Löwdin orthogonalization \citep{lowdin1950}, which Marzari and Vanderbilt \citeyearpar{marzari1997wannier} also use for this step.
 Unlike Gram--Schmidt it privileges no column, so no ordering of the basis is selected preferentially. It is a smooth function of the Gram matrix ($G = X^\top M X$) wherever it is positive definite. This step preserves the kernel exactly.
\end{enumerate}

The field is differentiable in $p$ since each step in the construction above is differentiable in $p$, and the field includes the kernel of the operator exactly and is $M$-orthonormal at every shape. Evaluating the field's columns does not require assembling the operator or an eigensolve.

\paragraph{Network architecture.}
We use a trunk-and-branch DeepONet \citep{lu2021deeponet}, where a sinusoidal trunk \citep{sitzmann2020siren}, shown as the position network in Figure~\ref{fig:pipeline}, maps position $x$ to a vector of spatial basis functions, and a branch (shape) network maps $p$ to a coefficient matrix that linearly combines them into the $k$ raw columns. Unlike a standard DeepONet, whose trunk depends only on $x$, we condition the trunk's last layers on $p$ via FiLM modulation of the frequency and phase of each sinusoidal activation \citep{perez2018film, chan2021pigan}, so that these basis functions can be shape-dependent.

\subsection{Learning frame fields}
\label{sec:learn}

We optimize the field with four terms. At a training shape, let $(\lambda_j, \varphi_j)$ be the band's eigenpairs and $\theta_1 \le \dots \le \theta_k$ the Ritz values of the learned columns.

A frame $W$ spans the lowest-frequency invariant subspace exactly when it minimizes $\mathcal{T}(W)$. Downstream applications also depend on the eigenvalues, so we ask in addition that the relative errors of the Ritz values,
\begin{equation}
  \frac{\theta_j - \lambda_j}{\lambda_j}, \qquad j = 1, \dots, k
  \label{eq:ritzerr}
\end{equation}
are small. Both conditions hold at the minimizer $W^*$, but away from it the relative Ritz errors decrease at very different rates, depending on how $W$ is optimized.

\paragraph{Log-Ritz.} The relative error in the eigenvalues of the reduced operator, in the log:
\[
\mathcal{L}_{\mathrm{ritz}} = \frac{1}{k} \sum_{j=1}^{k} \log \frac{\theta_j}{\lambda_j} \;\geq\; 0 ,
\]
nonnegative by \eqref{eq:interlacing}, zero exactly when the span is the true one.

\paragraph{Containment.} The part of each true mode outside the learned span:
\[
\mathcal{L}_{\mathrm{cont}} = \frac{1}{k} \sum_{j=1}^{k} \big\| (I - W W^\top M)\, \varphi_j \big\|_M^2 ,
\]
zero exactly when every true mode lies in the span. This loss has the same form as the span loss of NEO \citep{yang2026neo}.

\paragraph{Twist.} The twist $\tau(p)$ of Section~\ref{sec:subspaces-frames}, estimated with one random direction per shape per step,
\[
\begin{aligned}
\mathcal{L}_{\mathrm{twist}} &= d\, \big\| \operatorname{skew}\big(W^\top M\, \partial_v W\big) \big\|_F^2 , \qquad v \sim \text{uniform on } \mathbb{S}^{d-1}, \\
\mathbb{E}_v[\mathcal{L}_{\mathrm{twist}}] &= d\,\tau(p),
\end{aligned}
\]
where $\operatorname{skew}(A) = \tfrac{1}{2}(A - A^\top)$ and $\partial_v W$ is estimated by a finite difference along $v$, holding the mesh nodes and mass matrix fixed at $p$ (used on vessels, gummies, bicycle helmets, metallophone keys, and heat sinks), or advecting each node to $p + hv$ with updated mass matrix and kernel where surface velocities are available (used on shoes, ship propellers, and human bodies).

\paragraph{Conditioning.} A barrier keeping the raw Gram matrix $G = X^\top M X$ of Section~\ref{sec:rep} positive definite:
\[
\mathcal{L}_{\mathrm{cond}} = \operatorname{tr} G - \log \det G - (r + k) \;\geq\; 0 ,
\]
zero exactly when $G = I$. Because the learned columns are $M$-orthogonal to the kernel, $G$ is block diagonal with $I_r$ in its kernel block, so the barrier acts on the learned columns alone.

The field is trained on $\mathcal{L}_{\mathrm{ritz}} + \alpha\, \mathcal{L}_{\mathrm{cont}} + \beta\, \mathcal{L}_{\mathrm{twist}} + \gamma\, \mathcal{L}_{\mathrm{cond}}$. Training shapes are drawn from the parameter box by a Sobol sequence \citep{sobol1967distribution}; at each, one sparse eigensolve provides $(\lambda_j, \varphi_j)$.

\paragraph{Network sizes.} On the shoes of Figure~\ref{fig:pipeline} the trunk has six layers of width $512$ ($\omega_0 = 30$) and outputs $128$ functions, its last two layers are FiLM-modulated (width $128$), and the branch has two hidden layers of width $128$ before its output of $128\times k$ values. Every other family uses the same architecture except the human bodies (five-layer trunk of width $256$, $\omega_0 = 15$, outputting $64$ functions, with the last four layers modulated at width $256$), totaling $1.0$ to $3.0$ million parameters.

\section{Learning operators and functions in our frame field}
\label{sec:learnop}

\begin{figure*}[t]
  \centering
  \includegraphics[width=\textwidth]{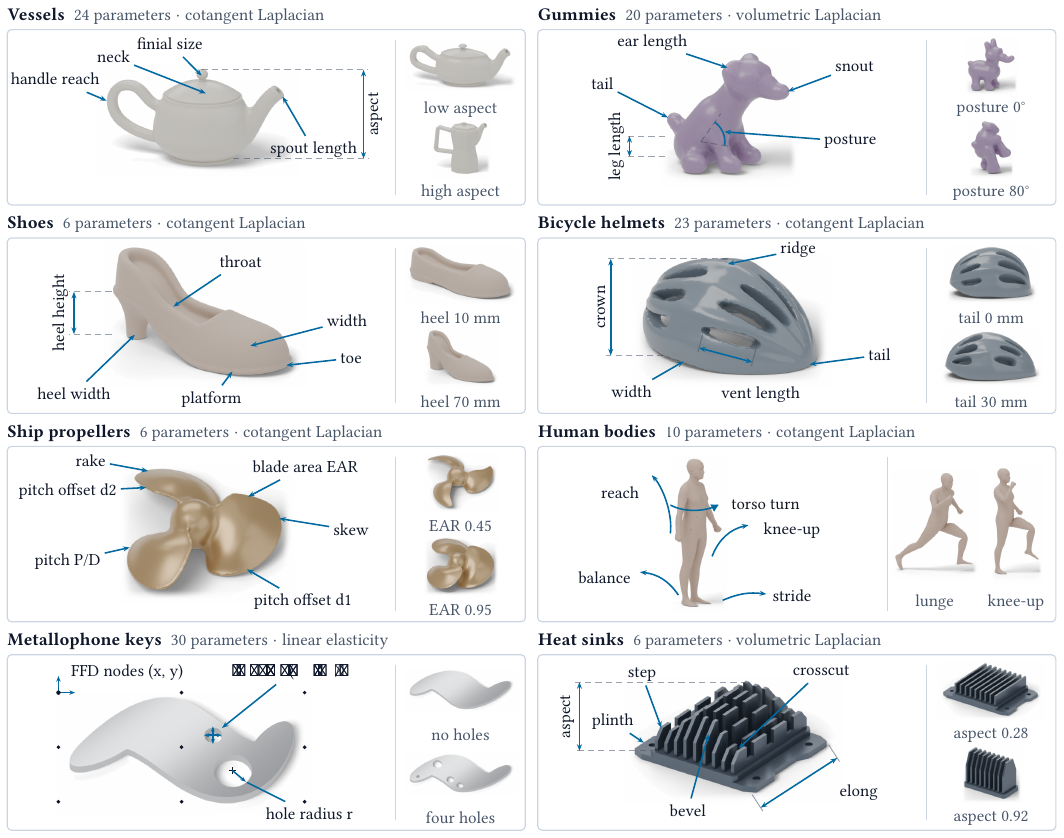}
  \caption{Our eight parameterized shape spaces, with $6$ to $30$ parameters, surface and volumetric operators (Laplacians and linear elasticity), and varying meshes and topology.}
  \Description{Eight labeled cards arranged in a four-by-two grid showing Vessels (24 parameters, cotangent Laplacian), Gummies (20 parameters, volumetric Laplacian), Shoes (6 parameters, cotangent Laplacian), Bicycle helmets (23 parameters, cotangent Laplacian), Ship propellers (6 parameters, cotangent Laplacian), Human bodies (10 parameters, cotangent Laplacian), Metallophone keys (30 parameters, linear elasticity), and Heat sinks (6 parameters, volumetric Laplacian). Each card shows an annotated example shape and two smaller variations.}
  \label{fig:shapespaces}
\end{figure*}

Interpolating or learning reduced operators across parameters needs them written in consistent coordinates, which model reduction obtains by aligning each sample to a reference \citep{amsallem2011online, amsallem2016arbitrary}. Our spectral frame field $W(p)$ provides such coordinates without aligning samples to a reference, so projected linear operators and functions can be represented by reduced coefficients learned directly from the shape parameters; solving for reduced coordinates or modal quantities at a new shape then needs no mesh, no operator assembly, and no full-space solve (a mesh is needed only to reconstruct the full spatial field).

\paragraph{Reduced operator.}
At shape $p$, the operator projected onto the subspace spanned by $W(p)$ is represented by the $k \times k$ matrix
\begin{equation}
  \hat K(p) = W(p)^\top K(p)\, W(p), \qquad W(p)^\top M(p)\, W(p) = I ,
  \label{eq:reducedop}
\end{equation}
whose eigenvalues are the Ritz values $\theta_j(p)$ defined in Section~\ref{sec:fixed}. Evaluating this projection directly requires assembling $K(p)$ on the mesh. To avoid this assembly at inference, we approximate the map $p \mapsto \hat K(p)$ with a small network whose output is a symmetric $k \times k$ matrix $S_\psi(p)$, and set $\hat K_\psi = \exp S_\psi$, which is symmetric positive definite by construction. Once the frame field $W$ is trained, we hold it fixed and fit $S_\psi$ in a separate stage in the log domain:
\begin{equation}
  \mathcal{L}_{\hat K} = \mathbb{E}_p \big\| S_\psi(p) - \log\!\big( W(p)^\top K(p)\, W(p) \big) \big\|_F^2 .
  \label{eq:reducedloss}
\end{equation}
The Ritz values of $K$ span several decades, and a loss on $\hat K$ itself is dominated by the largest of them. In the log domain, the matrix error $S_\psi - \log \hat K$ shifts each predicted log Ritz value by at most its spectral norm $\|S_\psi - \log \hat K\|_2$, giving the same relative error bound for low and high modes alike. When $K$ has a kernel, as elasticity does for rigid motions, $\hat K$ is formed from the learned columns $W$ alone.
At inference, for any shape $p$, we evaluate the network and solve $\hat K_\psi(p)\, y = \theta\, y$ to approximate the Ritz values of $K$ in the frame $W(p)$.
The eigenvalues of $\hat K_\psi$ approximate the Ritz values, which bound the eigenvalues of $K$ from above (Equation~\eqref{eq:interlacing}). Where an application needs the eigenvalues themselves, as in Section~\ref{sec:sound}, we multiply the eigenvalues of $\hat K_\psi$ by one correction factor for the shape space, the median ratio of exact eigenvalue to eigenvalue of $\hat K_\psi$ over the training shapes. Neither the eigenvalues of $\hat K_\psi$ nor the corrected values are guaranteed to bound the eigenvalues of $K$.

\begin{figure*}[p]
  \centering
  \includegraphics[width=\textwidth]{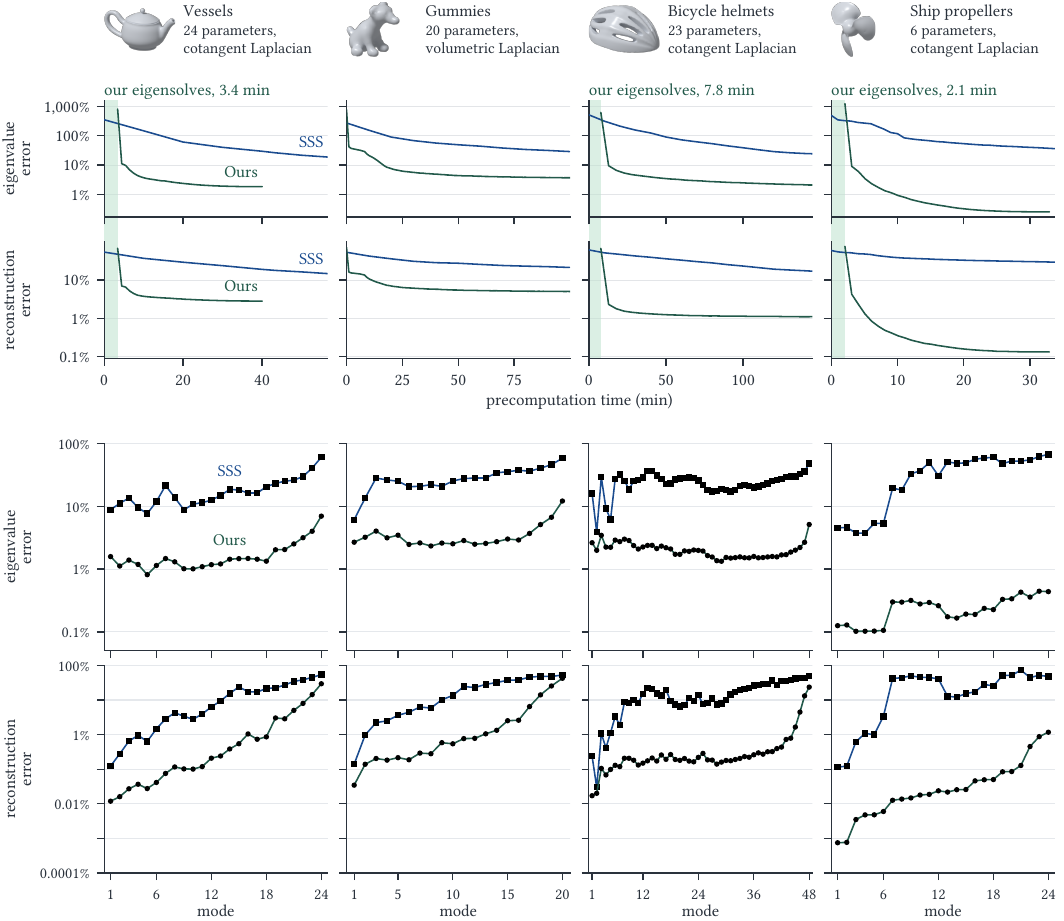}
  \caption{Error on four of the eight shape spaces. The top two rows plot error against total precomputation time for one run per method. Shape Space Spectra (SSS) needs no eigensolves and trains from the start; our field first spends the green band on its training eigensolves (the gummies compute theirs during training) and overtakes SSS soon after. The bottom two rows plot per-mode error at the precomputation times of Table~\ref{tab:eval}. Our field stays below SSS across every mode, by a factor of at least $1.2$, with error rising mainly near the band edge.}
  \Description{Four columns, one per shape space (vessels, gummies, bicycle helmets, ship propellers), each headed by a thumbnail with its name, number of parameters and operator. The top two rows plot eigenvalue error and reconstruction error against precomputation time in minutes, one curve for our field and one for Shape Space Spectra, with a light green band for our training eigensolves. The bottom two rows plot the same errors per mode on log scales, our field as green circles and Shape Space Spectra as blue squares.}
  \label{fig:timecurve}\label{fig:sss-ownmesh}
\end{figure*}

\begin{table*}[t]
  \centering
  \small
  \caption{Accuracy across eight shape spaces, averaged over at least $64$ validation shapes per space against exact sparse eigensolves. Eigenvalue error is the relative error of the subspace's Ritz values, and reconstruction error is the squared $M$-norm of each eigenvector's component outside the span. Our precomputation time includes training eigensolves. SSS is given at least as much precomputation time.}
  \label{tab:sss}\label{tab:eval}
  \tbsetup
  \tbthumbfile{Ves}{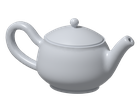}\tbthumbfile{Gum}{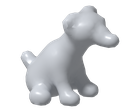}\tbthumbfile{Sho}{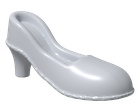}\tbthumbfile{Hel}{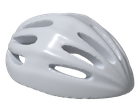}\tbthumbfile{Pos}{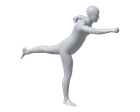}\tbthumbfile{Pro}{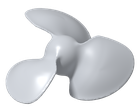}\tbthumbfile{Key}{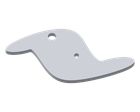}\tbthumbfile{Hea}{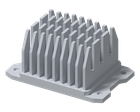}\def\tbhead{\toprule
  \multicolumn{2}{@{}l}{} & & & precomp. & & \multicolumn{5}{c}{eigenvalue error (\%), modes} & \lfh{reconstruction} & \multicolumn{3}{c@{}}{per query (ms)} \\
  \cmidrule(lr){7-11} \cmidrule(l){13-15}
  \multicolumn{2}{@{}l}{shape space} & & $k$ & (min) & steps & \lfh{1--5} & \lfh{6--10} & \lfh{11--15} & \lfh{16--20} & \lfh{all} & \lfh{error (\%)} & \lfh{CPU} & \lfh{GPU} & \multicolumn{1}{r@{}}{exact} \\
  \midrule}\def\tbbody{\tbblock{Ves} \lfrule
  \tbblock{Gum} \lfrule
  \tbblock{Sho} \lfrule
  \tbblock{Hel} \lfrule
  \tbblock{Pro} \lfrule
  \tbblock{Pos} \lfrule
  \tbblock{Key} \lfrule
  \tbblock{Hea}
  \bottomrule}\setlength{\tabcolsep}{0pt}\sbox{\tbbox}{\begin{tabular}{@{}K@{}}\tbhead\tbbody\end{tabular}}\setlength{\tbsep}{\dimexpr(\textwidth-\wd\tbbox)/28\relax}\ifdim\tbsep>3pt\setlength{\tbsep}{3pt}\fi
  \setlength{\tabcolsep}{\tbsep}\gdef\lfrowc{black}\begin{tabular*}{\textwidth}{@{\extracolsep{\fill}}K@{}}
  \tbhead
  \tbbody
  \end{tabular*}
\end{table*}

\paragraph{Functions and linear problems.}
We approximate a function on a shape by its projection onto the frame together with the kernel,
\begin{equation}
  u(p) \approx [R(p)\;W(p)]\, c(p), \qquad c(p) = [R(p)\;W(p)]^\top M(p)\, u(p) ,
  \label{eq:funcs}
\end{equation}
and represent a family of functions over shape space with a learned coefficient map $c_\eta(p)$. For a linear problem $A(p)\, u = f(p)$ whose symmetric positive definite operator $A(p)$ is either the training operator or a related linear operator (such as steady heat conduction in Section~\ref{sec:rsim}), Galerkin projection onto the frame yields the symmetric positive definite reduced operator $\hat{A}(p) = W(p)^\top A(p)\, W(p)$ and reduced right-hand side $b(p) = W(p)^\top f(p)$, retaining in the projection the kernel columns $R$ wherever $A$ is nonsingular on them. With $W$ likewise held fixed, we learn $p \mapsto \hat{A}_\psi(p)$ and $p \mapsto b_\zeta(p)$ as functions of the shape parameters, reducing each query to a small linear solve $\hat{A}_\psi(p)\, q = b_\zeta(p)$.

Both representations depend on the choice of frame. Replacing $W$ with $W Q$, for an orthogonal matrix $Q$, changes the reduced operator to $Q^\top \hat K Q$ and the coefficients to $Q^\top c$. A twisting frame rotates its basis vectors within the subspace as the shape parameters vary, which can change these entries even where the subspace, the operator and the function remain unchanged. A network representing either must then reproduce variation introduced by the frame in addition to the variation it is meant to capture.
With the twist term, the entries of the reduced operator are fitted with $1.1$ times lower error on held-out ship propellers and $1.3$ to $1.4$ times lower on held-out shoes. The twist term acts on the choice of frame within its span, changing how fast quantities written in the frame's coordinates, such as the reduced operator, vary over the shape space, and so how hard they are to learn (Figure~\ref{fig:twist-frames}).

\section{Evaluation across shape spaces and operators}
\label{sec:eval}

We evaluate how accurately our frame fields approximate the lowest-frequency invariant subspace across held-out shapes and remeshings, and compare against Shape Space Spectra (SSS)~\citep{changyue2025shapespacespectra}.

\begin{figure}[b]
  \centering
  \includegraphics[width=\columnwidth]{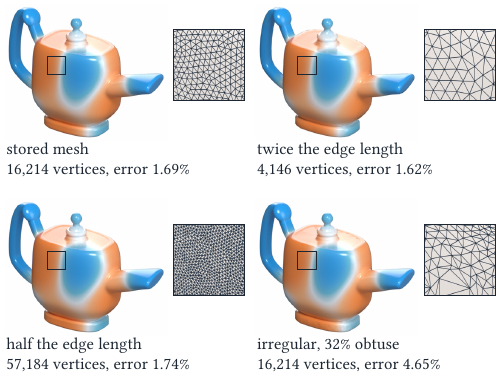}
  \caption{Consistent basis across remeshings. One trained field is evaluated on four meshes of the same validation shape, showing the first of $24$ basis functions and the eigenvalue error measured against each mesh's own eigensolve.}
  \Description{Four copies of one validation vessel shaded identically in orange and blue with wireframe mesh insets beside them: stored mesh (16,214 vertices, 1.69 percent error), twice the edge length (4,146 vertices, 1.62 percent error), half the edge length (57,184 vertices, 1.74 percent error), and irregular mesh with 32 percent obtuse triangles (16,214 vertices, 4.65 percent error).}
  \label{fig:remesh}
\end{figure}

\begin{figure*}[p]
  \centering
  \includegraphics[width=\textwidth]{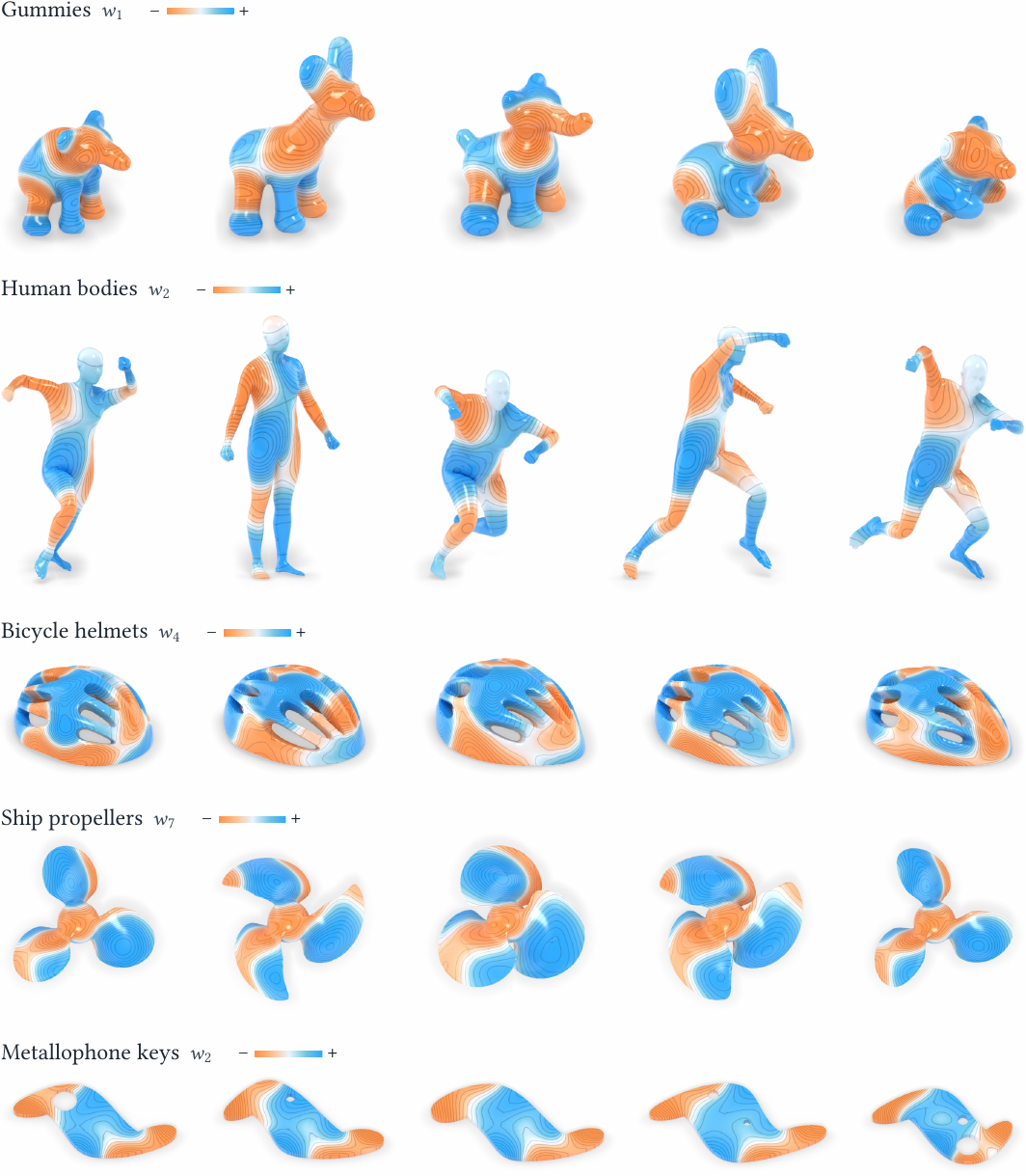}
  \caption{One learned basis function on five shapes from each of five shape spaces, falling on the same parts of every shape (orange negative, blue positive, one color scale per row). On the metallophone keys, the shading shows displacement normal to the plate.}
  \label{fig:gallery}
\end{figure*}

\begin{figure*}[t]
  \centering
  \begin{minipage}[t]{\columnwidth}
  \centering
  \includegraphics[width=\linewidth,trim=0bp 0bp 267.1475bp 0bp,clip]{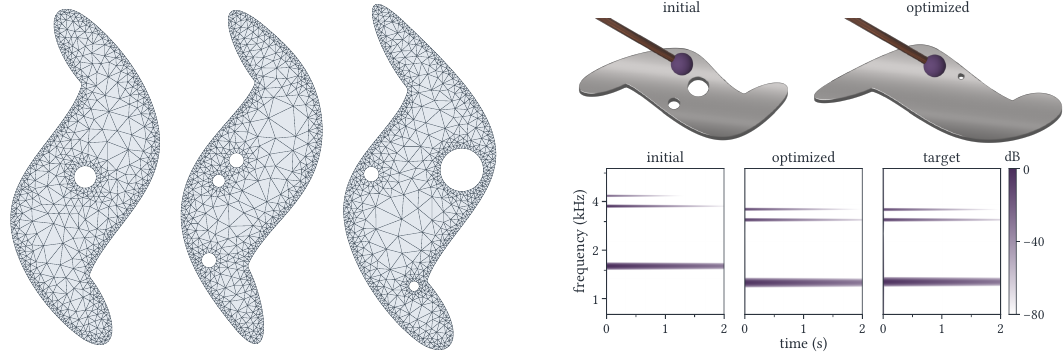}
  \caption{Varying topology in our $30$-parameter metallophone shape space. Because genus ranges from $0$ to $4$, each key is meshed independently with no shared connectivity.}
  \Description{Three S-curved metallophone key triangle meshes side by side with one, three, and four circular holes of different sizes, showing independent mesh connectivity across changing genus.}
  \label{fig:holes30c_wire}
  \end{minipage}\hfill
  \begin{minipage}[t]{\columnwidth}
  \centering
  \includegraphics[width=\linewidth,trim=267.1475bp 0bp 0bp 0bp,clip]{figures/sound.pdf}
  \caption{Inverse sound design without meshing or sparse eigensolves. Optimizing a metallophone key in our learned reduced operator matches a target sound in both pitch and strike amplitude across the first three partials.}
  \Description{Top shows initial and optimized metallic metallophone keys struck by a mallet. Bottom shows three frequency-versus-time spectrograms labeled initial, optimized, and target, where the optimized partial frequencies and amplitudes closely match the target.}
  \label{fig:sound-design}
  \end{minipage}
\end{figure*}

At each held-out shape $p$, we evaluate our frame field on that shape's mesh and compare it against exact sparse eigenpairs of $K(p)$ and $M(p)$. We report two span metrics across all eight shape spaces in Figure~\ref{fig:shapespaces} (Table~\ref{tab:eval}). The \emph{eigenvalue error} is the relative error~\eqref{eq:ritzerr} of the frame's Ritz values, and the \emph{reconstruction error} is the average squared $M$-norm fraction of each true mode lying outside the frame's span (the containment loss of Section~\ref{sec:learn}). Both our method and SSS are scored identically from the orthonormalized span of their output functions.

Within each row's total precomputation budget (counting both our training eigensolves and network training, with SSS given at least as much time), our fields outperform our implementation of SSS on all eight shape spaces, reducing eigenvalue error by $7.9{\times}$ to $147{\times}$ and reconstruction error by $4.3{\times}$ to $226{\times}$ (Table~\ref{tab:eval}, Figure~\ref{fig:timecurve}). Because SSS's error is still falling when this budget ends (Figure~\ref{fig:timecurve}), Table~\ref{tab:eval} compares both methods within this budget rather than at convergence. Table~\ref{tab:settings} lists our training settings for each shape space. All fields train with Adam in its AMSGrad variant (momentum parameters $0.95$ and $0.95$) and an exponential moving average of the weights with decay $0.999$, on one Apple M5 Max with $128$~GB of memory. The learning rate rises linearly over the first $5\%$ of steps and then follows a cosine decay to $10^{-6}$, except on the bicycle helmets, which train at a constant rate. The loss weights are $\alpha = 1$, $\beta = 3{\times}10^{-3}/d$ and $\gamma = 10^{-2}$, with finite-difference step $h = 10^{-3}$. The vessels, ship propellers and heat sinks use half the default learning rate of $10^{-3}$, because training at $10^{-3}$ spiked or diverged on them. The twist weight comes from a single-seed sweep on the human bodies, which kept $3{\times}10^{-4}$ at $d = 10$, scaled by $1/d$ to the other shape spaces.

\begin{table}[t]
\centering
\footnotesize
\setlength{\tabcolsep}{3.5pt}
\caption{Training settings for each shape space.}
\label{tab:settings}
\begin{tabular}{@{}l r r r c l@{}}
\toprule
Shape space & $d$ & $k$ & train & peak LR & twist \\
\midrule
Vessels             & 24 & 24 & 1,024 & $5{\times}10^{-4}$ & fixed \\
Gummies             & 20 & 20 & 4,066 & $5{\times}10^{-4}$ & fixed \\
Shoes               &  6 & 24 & 1,024 & $1{\times}10^{-3}$ & advected \\
Bicycle helmets     & 23 & 48 & 1,024 & $3{\times}10^{-4}$ & fixed \\
Ship propellers     &  6 & 24 & 1,024 & $5{\times}10^{-4}$ & advected \\
Human bodies & 10 & 17 & 1,024 & $1{\times}10^{-3}$ & advected \\
Metallophone keys   & 30 & 18 & 1,536 & $1{\times}10^{-3}$ & fixed \\
Heat sinks          &  6 & 80 & 1,024 & $5{\times}10^{-4}$ & fixed \\
\bottomrule
\end{tabular}
\end{table}

Evaluating a frame field on a mesh takes roughly the same CPU time as a sparse eigensolve (for example, $118$~ms against $102$~ms on a vessel in Table~\ref{tab:eval}), so on-mesh queries buy smooth cross-shape consistency (Figures~\ref{fig:teaser} and~\ref{fig:modes-trade}) rather than speed. Speedups come when we also learn reduced operators and right-hand sides in these coordinates, letting us solve linear problems directly from $p$ without meshing or assembly, such as computing reduced heat-sink temperatures in $1.0$~ms instead of $0.10$~s (Section~\ref{sec:rsim}).

Because our network takes spatial positions rather than vertex indices, we can evaluate it on different meshes of the same shape (Figure~\ref{fig:remesh}). Across $64$ validation vessels (measured with an earlier vessel field, while Figure~\ref{fig:remesh} shows the field of Table~\ref{tab:eval}), mean eigenvalue error stays nearly unchanged from $1.27\%$ on the stored mesh to $1.20\%$ and $1.32\%$ at twice and half the edge length, rising to $8.07\%$ on irregular meshes with an average of $33\%$ obtuse triangles. Figure~\ref{fig:gallery} shows one learned basis function staying consistent across shapes in each family.

\section{Applications}

We demonstrate our spectral frame field on four applications. We optimize modal pitches and strike amplitudes for sound design using a learned reduced operator (Section~\ref{sec:sound}), transfer functions across shapes in the frame's coordinates for shape correspondence (Section~\ref{sec:transfer}), use the frame's columns as skinning weights for reduced elastodynamics (Section~\ref{sec:elasto}), and solve steady heat conduction with a learned reduced operator and right-hand side (Section~\ref{sec:rsim}).

\subsection{Sound design}
\label{sec:sound}

We apply our spectral frame field to the contact-sound design problem of \citet{bharaj2015}, where we would like to find a shape whose struck sound matches a target in pitch and strike amplitude. In linear modal sound~\citep{vandendoel1998, obrien2002}, a struck object rings as a sum of decaying sinusoids. Each eigenpair $K(p)\varphi_i = \lambda_i M(p)\varphi_i$ gives one mode's frequency $\sqrt{\lambda_i}/2\pi$ and, for strike force $f$, its strike amplitude $|\varphi_i^\top f|$. \citet{bharaj2015} optimize $p$ so that these frequencies and amplitudes match a target sound.

Instead of solving this large sparse eigenproblem at every optimization step, we project $K(p)$ and $f$ onto the $18$ learned columns $W(p)$ of our frame field. Because $W(p)$ varies smoothly across meshes and topologies, we predict the reduced stiffness $\hat K(p) = W^\top K W$ and reduced strike vector $b(p) = W^\top f$ directly from $p$ (Section~\ref{sec:learnop}). Each step then solves only an $18{\times}18$ eigenproblem, scaled by the training correction factor $0.9666$, with no meshing, assembly, or sparse eigensolve. Unlike frequency-only objectives~\citep{changyue2025shapespacespectra} or free-amplitude audio fits~\citep{jin2024diffsound}, both pitch and strike amplitude come directly from the geometry.

\begin{figure}[t]
  \centering
  \includegraphics[width=\columnwidth]{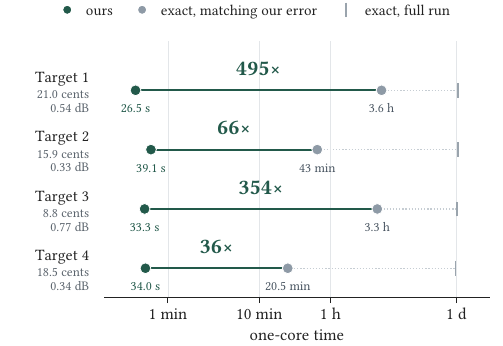}
  \caption{Sound design runtime on four targets, from our final design (errors at left) to when exact sparse eigensolves first match both pitch and amplitude ($133$~s vs.\ $8$~h total). Full exact runs finish near one day.}
  \Description{Single-column log-time horizontal range plot for four sound-design targets with a one-row legend (Ours, Exact match, Exact full run), comparing our one-core time (26.5 to 39.1 seconds, 133 seconds total) against exact sparse eigensolves to first match our pitch and amplitude errors (20.5 minutes to 3.6 hours, 8 hours total; 36x to 495x per target and over 200x overall), with dotted lines ending at full-run ticks near one day.}
  \label{fig:sound-time}
\end{figure}

We test on a $30$-parameter family of aluminum metallophone keys whose outline and four holes vary genus from $0$ to $4$ (Figure~\ref{fig:holes30c_wire}). Because topology changes across the family, each of the $1{,}536$ training and $64$ validation shapes has its own mesh of $5{,}850$ to $10{,}800$ quadratic tetrahedra. Starting from one common shape, we optimize four held-out validation targets (the first three partial frequencies and first six strike amplitudes). We use the two-stage sequential quadratic programming method of \citet{bharaj2015} with automatic differentiation and select each final design with the reduced model alone. Evaluated by exact eigensolves, our four final designs reach worst errors of $8.8$ to $21.0$ cents in pitch and $0.33$ to $0.77$~dB in strike amplitude over the first three partials (Figure~\ref{fig:sound-design}). The reduced model scores them within $0.09$ cents, so the remaining error comes from model approximation rather than the search.

\begin{figure*}[t]
  \centering
  \includegraphics[width=\textwidth]{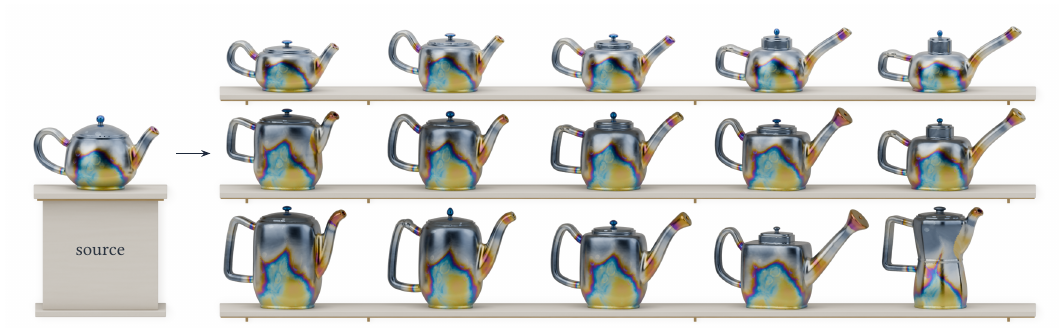}
  \caption{Landmark-free texture transfer to $15$ validation vessels. Oxide-film thickness is mapped from the source using our frame field alone, with no landmarks or refinement such as ZoomOut. Thin tear seams affect $6$ to $10\%$ of triangles, with jumps around $5\%$ of source height, largest on the most dissimilar shape.}
  \Description{A heat-blued iridescent steel source vessel on a plinth at left with an arrow pointing to fifteen validation vessels arranged on three shelves, each rendered with the transferred iridescent oxide-film texture.}
  \label{fig:vessel-correspondence}
\end{figure*}

For comparison, we run the same optimizer with an exact sparse eigensolve at every evaluation, using forward differences across remeshes because changing topology precludes a fixed mesh. Matching our designs in both pitch and amplitude takes exact sparse eigensolves $20$ minutes to $3.6$ hours per target, or $8$ hours across all four. Our four runs take $133$~s on one CPU core, $36{\times}$ to $495{\times}$ faster per target and over $200{\times}$ faster overall (Figure~\ref{fig:sound-time}). Run to completion over roughly one day per target, exact sparse eigensolves reach under $1$ cent and $0.1$~dB. Our one-time precomputation takes $1{,}536$ training eigensolves, $1.8$ hours of GPU training, and $10.5$ minutes of operator fitting, paid once for any number of targets. As in \citet{bharaj2015}, we ignore acoustic radiation, and we compare against exact sparse eigensolves rather than learned per-shape solvers such as NeuralSound~\citep{jin2022neuralsound}. Evaluating our frame field on a mesh also gives the spatial mode shapes needed to move the strike point or compute near-field sound.

\subsection{Shape correspondence}
\label{sec:transfer}

\begin{figure}[b]
  \centering
  \includegraphics[width=\columnwidth]{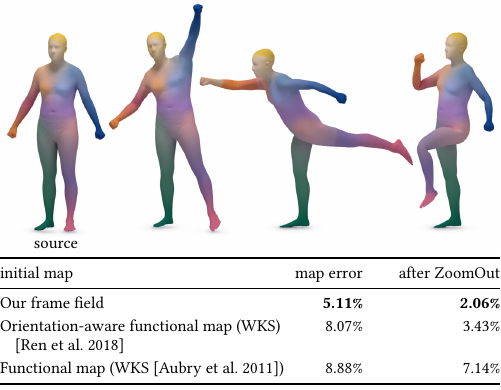}
  \caption{Correspondence across human bodies using our frame field's column identities as a functional map. Map error is mean geodesic distance relative to height over $64$ validation shapes, refined with ZoomOut~\citep{melzi2019zoomout} from $18$ to $80$ modes. Only our initial maps avoid an eigensolve. The renderings show initial maps.}
  \Description{Top shows a color-coded rest human body labeled source beside three articulated poses with matching color transfer. Bottom shows a table comparing initial map error and error after ZoomOut for our frame field (5.11 percent and 2.06 percent) against orientation-aware functional maps (8.07 percent and 3.43 percent) and WKS functional maps (8.88 percent and 7.14 percent).}
  \label{fig:bodycorr}\label{tab:transfer}
\end{figure}
\begin{figure*}[t]
  \centering
  \includegraphics[width=\textwidth]{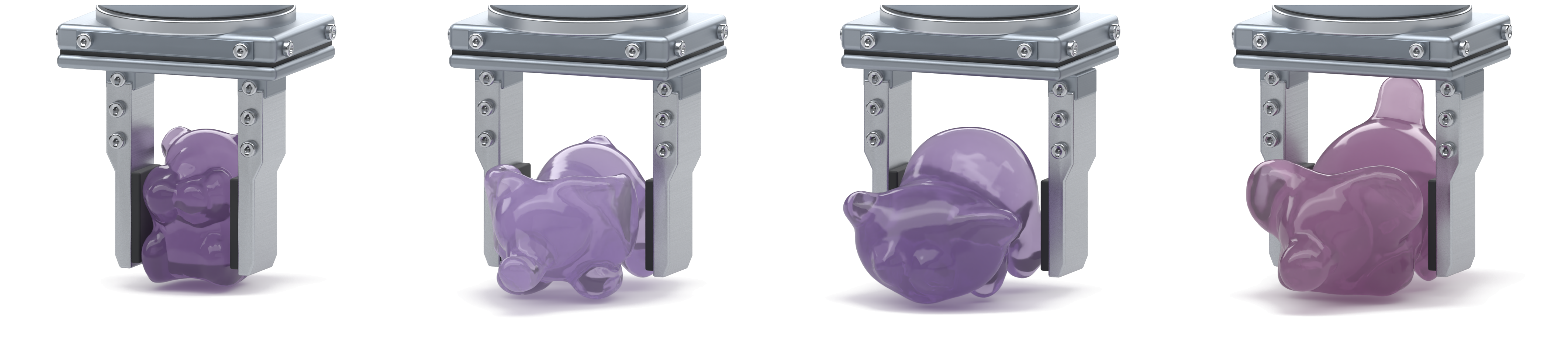}
  \caption{Reduced nonlinear elastodynamics on four gummy animals. Columns of our Laplacian frame field provide skinning weights on each animal's own mesh.}
  \Description{Four translucent purple gummy animals (a bear, a pig, a cat, and a dog) compressed between the parallel jaws of a metallic mechanical gripper.}
  \label{fig:gripper_six}
\end{figure*}
Because our frame field assigns a smooth basis of $k$ functions to every shape, we can identify the $j$th basis function at shape $p$ with the $j$th basis function at shape $q$. This defines a linear map between the two subspaces, $W(p)\,c \mapsto W(q)\,c$ for any coefficient vector $c \in \R^k$, which is a functional map~\citep{ovsjanikov2012functional} between the low-frequency Laplacian eigenspaces of any two shapes in the family. Unlike collection-wide methods that synchronize pairwise functional maps~\citep{huang2014functional, wang2013rotations}, we obtain this correspondence across the entire shape space directly from the frame field, with no pairwise optimization and no descriptors.

To convert this functional map into a point-to-point map from shape $q$ to shape $p$, we match each row of $W(q) \in \R^{n(q) \times k}$ to its nearest row of $W(p)$ using a spatial search structure~\citep{ovsjanikov2012functional}. Each node on $q$ thus maps to the node on $p$ where the $k$ basis functions take the closest values, requiring no landmarks (Figure~\ref{fig:vessel-correspondence}). On triangles whose vertices map to non-adjacent regions of the source, we render the texture of one vertex. This nearest-neighbor lookup is the only pairwise step in building the map.

We evaluate these maps on the $10$-parameter human bodies ($4$ shape and $6$ pose parameters, $17$ learned Laplacian modes plus the constant), mapping $64$ validation shapes on independent meshes of $11{,}037$ to $15{,}097$ vertices to the rest pose (Figure~\ref{fig:bodycorr}). These bodies are generated by posing a base mesh. Our method does not use this, but the base mesh lets us measure the geodesic error of the actual point-to-point map. Our frame field achieves lower mean geodesic error than both orientation-aware~\citep{ren2018orientation} and standard WKS~\citep{aubry2011wks} functional maps, at $5.11\%$ against $8.07\%$ and $8.88\%$ initially, and $2.06\%$ against $3.43\%$ and $7.14\%$ after ZoomOut refinement (as a percentage of rest height).

\begin{figure*}[t]
  \centering
  \includegraphics[width=\textwidth]{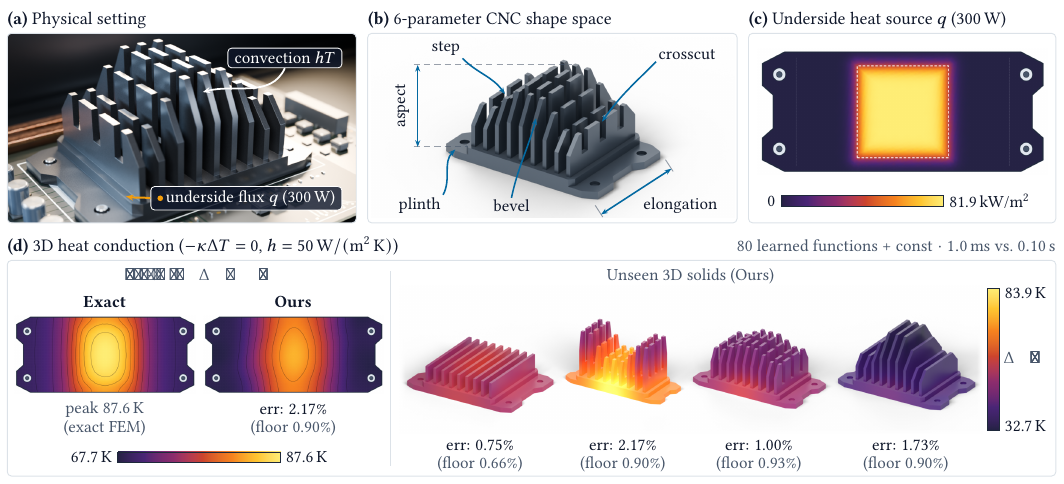}
  \caption{Steady heat conduction in reduced coordinates. Predicting the reduced operator and right-hand side from shape parameters gives the $81$ reduced temperature coordinates in $1.0$~ms without a mesh, compared to $0.10$~s for the full linear solve. Over $128$ validation solids, mean relative temperature error is $1.40\%$, compared to $0.94\%$ using $81$ exact eigenfunctions.}
  \Description{Four-panel figure showing (a) a finned heat sink with underside heat flux and air convection, (b) its six CNC shape parameters, (c) the 300 W underside square die heat source, and (d) exact versus reduced underside temperature maps alongside four unseen 3D heat sinks shaded by steady-state temperature with errors from 0.75 to 2.17 percent.}
  \label{fig:heatsink}
\end{figure*}

\subsection{Reduced elastodynamics}
\label{sec:elasto}
{\emergencystretch=1em Reduced elastodynamics often restricts motion to a subspace spanned by skinning weights, blending one affine transformation per weight function. \citet{benchekroun2023} choose weights minimizing the expected elastic energy of the subspace; for a homogeneous co-rotational material, these are the lowest eigenfunctions of the volumetric Laplacian with Neumann boundary conditions. Because the subspace depends only on the span of the weights, the columns of a Laplacian frame field can take their place. In Figure~\ref{fig:gripper_six}, we evaluate the $20$ learned functions of the gummy field (Table~\ref{tab:sss}) and the constant on each animal's own mesh and use them as skinning weights for reduced nonlinear elastodynamics.\par}

\subsection{Steady heat conduction}
\label{sec:rsim}

{\emergencystretch=2em Finally, we model steady heat conduction in the $6$-parameter solid heat sinks of Figure~\ref{fig:heatsink}. Inside each solid, we solve $-\kappa \Delta T = 0$ for the temperature rise $T$ above ambient air (with thermal conductivity $\kappa = 200~\text{W/(m}\cdot\text{K)}$), subject to an incoming flux $\kappa \partial_n T = q$ totaling $300$~W on a $60{\times}60$~mm underside die ($5$~mm soft edges) and convective cooling $-\kappa \partial_n T = h T$ with $h = 50~\text{W/(m}^2\cdot\text{K)}$ on every other face. Discretizing with linear tetrahedra gives a symmetric positive-definite linear system $A(p)\,T = f(p)$ on each shape. Using our frame of $80$ learned functions and the constant, we predict the projected matrix $\hat A(p)$ and right-hand side $b(p)$ directly from $p$ (trained on $1{,}024$ solids), so solving the $81{\times}81$ reduced system takes $1.0$~ms with no mesh or operator assembly, compared to $0.10$~s for the full linear solve; evaluating the frame on a mesh reconstructs the full spatial temperature field. Across $128$ validation heat sinks, our relative $L^2$ temperature error is $1.40\%$, compared to $0.94\%$ for Galerkin projection onto the $81$ lowest exact eigenfunctions of each shape. Both smooth bases slightly round off the peak temperature directly over the die, with ours $4.2\%$ low and the exact eigenfunctions $3.9\%$ low.\par}

\section{Limitations and future work}\label{sec:limits}

Each spectral frame field is defined over a particular parameterized shape space, so a new space requires training a new field from scratch. Likewise, the correspondence of Section~\ref{sec:transfer} holds within one family whose shape parameter is known, not between arbitrary pairs of shapes, because the parameter specifies which shape sits at each point of the space rather than which point on one surface matches which point on another, and across a change of genus no continuous one-to-one map between the surfaces exists. When shapes lack an explicit parameterization, geometry-input methods such as NEO \citep{yang2026neo} and NeuralSound \citep{jin2022neuralsound} are more suitable, as they are pretrained once across diverse shapes without shape parameters. Conversely, when a parameterized shape space shares a single discretization or maps cleanly to one reference domain, fixed-mesh subspace regression \citep{li2026den} and classical reduced-basis or aligned model-reduction methods \citep{rozza2008reducedbasis, amsallem2011online} avoid learning a spatial field over changing meshes, can achieve higher accuracy, and in some settings provide error bounds.

Two further limits belong to any smooth basis of the lowest $k$ modes. First, the lowest-frequency invariant subspace stays smooth only while $\lambda_k < \lambda_{k+1}$. Where this band-edge eigenvalue gap closes at a generic crossing, the $k$th and $(k+1)$st modes trade membership and the subspace jumps, so a smooth field can only approximate it, contributing to higher errors near the top of the band (Figure~\ref{fig:sss-ownmesh}). Second, a small smooth basis cannot resolve sharp, localized spatial features or concentrated loads. For example, replacing the single heated die on the heat sinks of Figure~\ref{fig:heatsink} with several separate dies on the same face causes reduced solves in both our frame field and the same number of exact eigenfunctions to merge the dies into one warm region and underestimate the peak temperature.

Our learned reduced operators cover only linear problems. Nonlinear problems such as large-deformation elastodynamics (Section~\ref{sec:elasto}) still require quadrature points on the mesh at every step to evaluate nonlinear elastic energies and resolve contact, so the frame field provides skinning weights rather than bypassing meshing. Both elastic applications in this paper (Sections~\ref{sec:sound} and~\ref{sec:elasto}) also assume a single homogeneous material, whereas real mechanical parts and characters often combine stiff and soft regions whose interfaces introduce sharp gradients and localized deformation modes.

\paragraph{Future work.}
Spectral frame fields provide a smooth reduced coordinate system for linear physics over parameterized shape spaces. Learning reduced nonlinear elastic energies or hyperreduction rules directly in these coordinates could extend fast reduced simulation beyond linear problems. Handling heterogeneous and multi-material objects, where material distributions vary alongside geometry, would further broaden spectral frame fields to realistic composite assemblies and anatomical models. More broadly, we hope this work encourages working with smooth frames rather than trying to make individual eigenfunctions behave!

\begin{acks}
The authors acknowledge support from the Canada Foundation for Innovation (John R. Evans Leaders Fund (project 43980)), the Ontario Research Fund, and the Natural Sciences and Engineering Research Council of Canada Discovery Grant (RGPIN-2026-07992). We thank Onshape (PTC) for in-kind support through an API usage exception, which we used to sample shapes from parametric CAD documents.

AI coding agents (Anthropic Claude and Google Gemini) were used in this work in accordance with the ACM Policy on Authorship. They were used to write and run experiments and evaluation scripts, render figures, and help write and edit the text. The authors posed the problem, designed the method and the experiments, and structured its presentation, over a year and a half of full-time work by the first author. All authors take full responsibility for all content of this work and are accountable for its correctness and integrity.

We thank Ayesha Noon for design guidance on the figures.
\end{acks}

\bibliographystyle{ACM-Reference-Format}
\bibliography{references}
\end{document}